\documentclass[preprint]{elsarticle}

\usepackage{graphicx}
\usepackage{wasysym}
\usepackage{color}

\begin{document}

\hyphenation{To-po-gra-phy}

\newcommand{\didv}{\ensuremath{\mathrm{d}I/\mathrm{d}V}}
\newcommand{\iv}{\ensuremath{I(V)}}
\newcommand{\mV}{\mathrm{mV}}
\newcommand{\uV}{\ensuremath{\mu\mathrm{V}}}
\newcommand{\uA}{\ensuremath{\mu\mathrm{A}}}
\newcommand{\It}{\ensuremath{I_\mathrm{t}}}
\newcommand{\Vb}{\ensuremath{V_\mathrm{bias}}}
\newcommand{\Qf}{\ensuremath{Q_\mathrm{f}}}
\newcommand{\qe}{\ensuremath{e}}
\newcommand{\sli}{$S_\mathrm{LI}$}
\newcommand{\siv}{$S_\mathrm{LI,IV}$}
\newcommand{\sfu}{$S_\mathrm{LI,FV}$}
\newcommand{\CO}{(Color Online)\ }
\newcommand{\RA}{\textsf{``R1''}}
\newcommand{\RB}{\textsf{``R2''}}
\newcommand{\ROI}{\textsf{``ROI''}}
\newcommand{\CB}[1]{\textsf{``CB{#1}''}}
\newcommand{\hl}[1]{#1}
\newcommand{\SA}{\textsf{``1''}}
\newcommand{\SB}{\textsf{``2''}}
\newcommand{\nms}{\ensuremath{\mathrm{nm}^2}}
\newcommand{\dC}{\ensuremath{^\circ\mathrm{C}}}

\makeatletter
\def\ignorecitefornumbering#1{%
     \begingroup
         \@fileswfalse
         #1%                     % do \cite comand
    \endgroup
}
\makeatother

\def\anonymous{0}

\title{Surface structures on Te(0001) observed by STM}
\if\anonymous0
\author{Michael Dreyer}
%\email{dreyer@lps.umd.edu}
\author{Pengke Li, Robert E. Butera}
\affiliation{Department of Physics, University of Maryland, College Park, MD 20740, USA.}
\affiliation{Laboratory for Physical Sciences, 8050 Greenmead Drive, College Park, MD 20740, USA.}
\else
\author{Withheld for double blind review.}
\affiliation{Withheld for double blind review.}
\fi

\date{\today}

\begin{abstract}
We imaged various surface reconstruction on two semiconducting tellurium (0001) single crystals using a low-temperature scanning tunneling microscopy (LT-STM) system. One of the crystals was heated to the point of tellurium sublimation. It reveals a $2\times 2$ reconstruction on small hexagonal terraces, predominantly a $4\times 3$ and a novel, apparently compressed $6\times 2$ reconstruction. The $6\times 2$ reconstructed surface exhibits 1~\AA\ high steps between terraces which is not feasible within the established crystal structure. We thus propose a novel modified structure which accommodates 1~\AA\ steps. A second crystal displayed widely spaced atomic rows with a quasi-random atomic arrangement in between. Furthermore, scanning tunneling spectroscopy data show in-gap states tied to these rows. In this study, neither crystal ever showed a clear $2\times 1$ reconstruction as expected from an earlier \hl{low-energy electron diffraction (LEED)} study. Also, despite multiple rounds of preparation in ultra-high vacuum amorphous regions remained on both crystals.
\end{abstract}

\maketitle

\section{Introduction}
%\cite{Wu_2017} beta Te: indirect to direct bandgap transition
%\cite{doi:10.1143/JPSJ.28.36} band structure calc

Tellurium is a chalcogen with a rare single crystal growth mode. It forms as quasi one dimensional, helical chains of covalently bound Te atoms with a periodicity of three atoms. The chains are held together in a triangular lattice by van der Waals forces to form a three dimensional crystal structure. In this form, Te is semiconducting with a bulk band gap of approximately 0.36~eV\cite{RIGAUX1962805}. The (0001) surface exposes unsaturated bonds which can reconstruct and may host interesting surface states. Several predictions for the electronic structures of the Te(0001) surface, with some support from \hl{angle-resolved photoemission spectroscopy (ARPES)} measurements, range from Weyl semi-metal or possible topological insulator\cite{PhysRevLett.114.206401} to Weyl nodes\cite{PhysRevB.95.125204,PhysRevB.97.035158} as well as in-gap crossing states\cite{PhysRevB.96.115446,PhysRevB.97.201402}.

Some STM work has been performed on {\em in situ} grown Te films on \hl{highly-oriented pyrolithic graphite (HOPG)}\cite{C7NR04085G}, Graphene\cite{doi:10.1021/acs.nanolett.7b01029} and Au\cite{doi:10.1021/jp970565q} substrates. However, Te films tend to grow with the c-axis parallel to the surface -- with the possible exception of films grown on Cu(111)\cite{1968SurSc..12..269A} -- and thus are not exposing the (0001) surface we were interested in. It is, however, possible to grow single crystals using the Czochralski method\cite{SHIH1978492}. An earlier \hl{low-energy electron diffraction (LEED)} study\cite{ANDERSSON1968284} found $120^\circ$ rotated domains of a $2\times1$ surface reconstruction. In this work, we followed the final cleaning procedures in ultra-high vacuum as described in \cite{ANDERSSON1968284}. We discuss our low temperature scanning tunneling microscopy and spectroscopy data obtained on two Te samples at a measurement temperature of 77~K.

\section{Tellurium lattice and (0001) surface structure}

\begin{figure}%
\includegraphics[height=2.5cm]{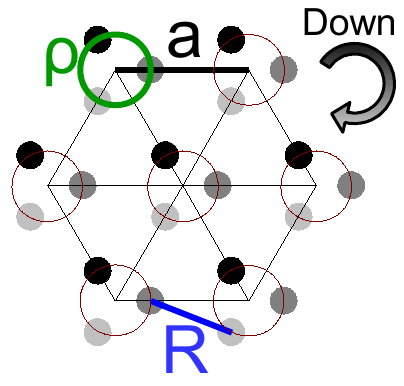}\hfill%
\includegraphics[height=2.5cm]{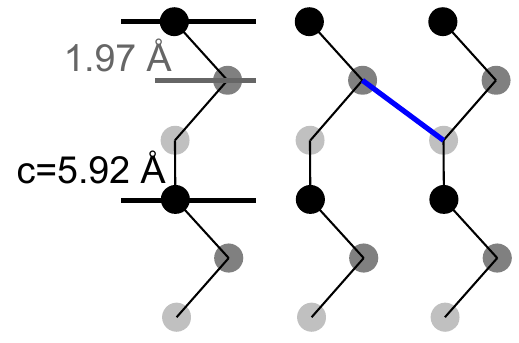}\hfill%
\includegraphics[height=2.5cm]{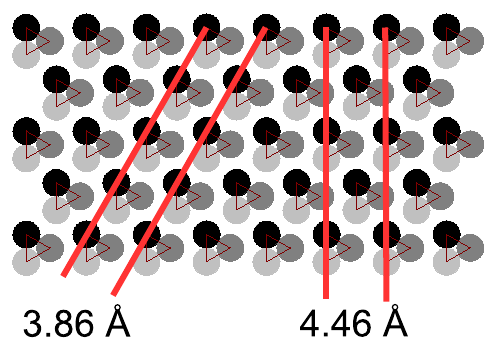}%
\caption{\CO Crystal structure of tellurium. Left: top view of the (0001) surface showing the arrangement of the Te columns. The points represent atoms shaded to show the respective layer depth. Indicated are: lattice constant $a_\mathrm{Te}=4.46$~\AA, column radius $\rho=1.17$~\AA, and nearest neighbor distance in adjacent columns $R=3.49$~\AA. Center: Side view of the lattice structure with lattice constant $c=5.92$~\AA\ and smallest step height of $c/3=1.97$~\AA. Right: larger top view of the (0001) surface. Indicated are the atomic row distance of $3.86$~\AA\ and the lattice constant $a_\mathrm{Te}$.}\label{fig:tellurium}%
\end{figure}

Figure \ref{fig:tellurium} shows the lattice structure according to X-ray data in \cite{PhysRev.25.333,doi:10.1063/1.1746893}. The crystal is composed of covalently-bound helical Te columns of radius $\rho=1.17$~\AA\ and a unit cell height of $c=5.92$~\AA. With three atoms in the unit cell the smallest vertical distance expected on the (0001) surface is $c/3=1.97$~\AA. The columns are held together in a triangular lattice by van der Waals forces with a lattice constant of $a_\mathrm{Te}=4.46$~\AA. The smallest distance of two atoms in neighboring columns is $R=3.49$~\AA. Based on the crystal structure we expect to find single step heights of $\Delta z\sim2$~\AA\ in topographic STM data. In fast Fourier transforms (FFT) of atomically resolved STM images we expect signals at multiples of $a_\mathrm{Te}=4.46$~\AA\ or the inter-row distance of $a_\mathrm{r}=3.86$~\AA.

\section{Sample preparation and measurement}

%For the record, the solution I used for the cutting is HNO3(10mL):H2O(20mL):CrO3(5g). After the cutting, the sample undergoes chemical polishing: 1. in new solution same as that for the cutting, then 2. rinsed in DI water, and 3. rinsed in 30% HCl. This 3-step polishing was repeated for multiple times until the surface is smooth.

The samples were cut from a larger Te single crystal using an acid saw\cite{ELAZAB19751} with a cutting solution of HNO$_3$(10 ml):H$_2$O(20 ml):CrO$_3$(5 g). The cut pieces were then polished following\cite{AHMED1971299,ELAZAB19751,sewell76} using a fresh batch of the cutting solution, rinsed in deionized water and then rinsed with a 30\% HCl solution. The polishing steps were repeated several times to achieve an optically smooth surface. The finished pieces were mounted on copper sample studs using spot-welded strips of Ta foil. We used two (0001) oriented pieces (Sample \SA\ and \SB) in this study, while a third sample was characterized by Laue X-ray diffraction. The latter showed a diffraction pattern similar to\cite{ELAZAB19751} (See appendix Fig.~\ref{fig:laue_app}). Samples \SA\ and \SB\ where introduced into the \hl{ultra-high vacuum (UHV)} preparation chamber \hl{(base pressure $P_\mathrm{b}\le2\cdot10^{-10}$~mbar)} of our low-temperature STM system
\if\anonymous0
\cite{our_4K_system}.
\else
[Anonymous].
\fi
Here, the samples were further cleaned by \hl{combined} argon ion etching \hl{(typical: $E_\mathrm{Ar}=250$~eV, $P_\mathrm{Ar}\sim 2 \cdot 10^{-5}$~mbar, $I_\mathrm{Ar}\sim 0.7$~\uA) and heating at a temperature} below 300~\dC\ \hl{for 20 hours}. Afterward, they were put into the STM at \hl{a base temperature of $T_\mathrm{b}=77$~K}. \hl{The samples were measured using etched tungsten tips with the bias voltage applied to the sample}. \hl{For acquiring \didv\ spectra, the bias voltage was modulated at $f_\mathrm{mod}=1.973$~kHz with an amplitude consistent with the bias voltage step size. The derivative was then measured using a Stanford Reasearch Systems SR830 lock-in amplifier.} Since the tip was easily contaminated with Te, each sample was replaced by a Ag(111) single crystal several times to clean the tip by high-voltage field emission. \hl{We also used this as an opportunity to reaffirm the z calibration of the scanner.} The UHV Te cleaning process was repeated \hl{for as little as one hour} before reinserting the Te sample.

During the second heating step of sample \SA\ we accidentally exceeded the temperature for Te sublimation for about 2 h. This resulted in a surface with exceedingly high step bunches. However, the terraces in between yielded several surface reconstructions.

\section{Results and discussion}

We observed two prevalent reconstructions on sample \SA\ and a complex pattern on sample \SB. We tentatively identified the reconstructions as $4\times3$ and $6\times2$ from the observed spacing. We also observed -- once \hl{(just mentioned for completeness)}  -- a $2\times2$ reconstructed region with an area $<100$~\nms. The complex structure seen on sample \SB\ consists of parallel rows of atoms with a quasi random atomic arrangement in between the rows.  

\subsection{Sample \protect\SA: $2\times2$}
% lattice: 4.46, row: 3.86 ,2x2: 7.72 
\begin{figure}%
%\parbox[b]{.33\columnwidth}{\includegraphics[width=.135\columnwidth]{2x2small.pdf}
%\includegraphics[width=.135\columnwidth]{2x2fft.pdf}\\
%\includegraphics[width=.3\columnwidth]{2x2medium.pdf}}%
%\parbox[b]{.33\columnwidth}{\includegraphics[width=.32\columnwidth]{2x2larger.pdf}}%
%\parbox[b]{.33\columnwidth}{\includegraphics[width=.32\columnwidth]{2x2big.pdf}}%
\includegraphics[width=.95\columnwidth]{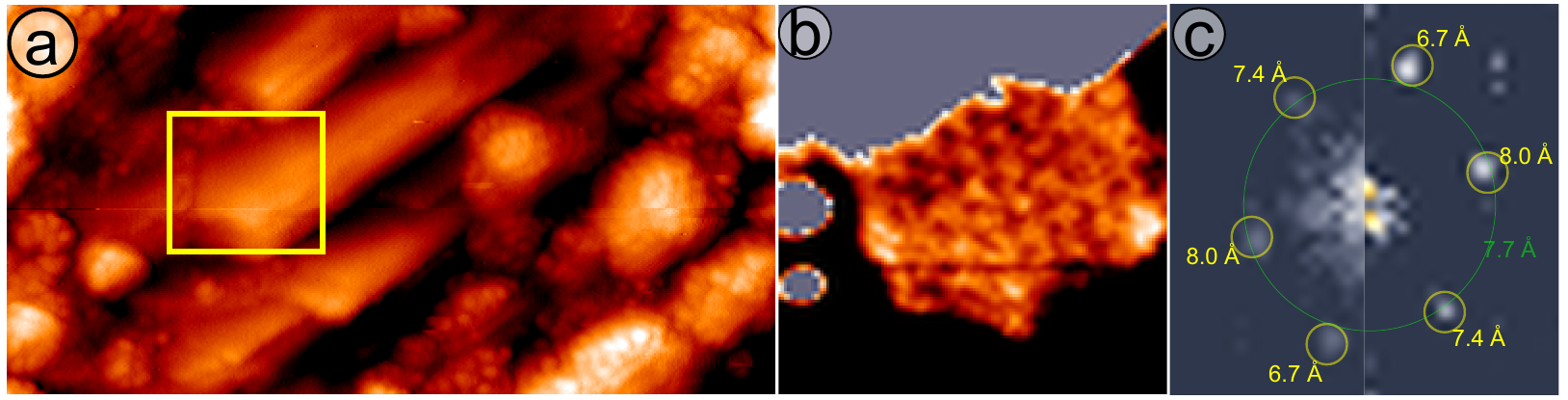}
\caption{\CO  Overview image (a) shows a small hexagonal terrace within a region with no large scale order. (b) Hexagonal terrace showing a $2\times2$ reconstruction. (c) FFT image of (b). The right half is processed to emphasize the FFT spots of the lattice (see \ref{app:FFT}). (Imaging parameters: (a) $55$~nm$\times22.5$~nm, $\Vb=3.75$~V, $I=15$~pA, (b) $9\times9$~\nms, $\Vb=3.5$~V, $I=20$~pA}\label{fig:2x2fig}%
\end{figure}

As mentioned above, the $2\times2$ surface reconstruction was observed exactly once on a small hexagonal terrace shown in Fig.~\ref{fig:2x2fig}b). The Fourier transform (c) shows clearly a triangular pattern with a length scale of 7.5 \AA\ which matches twice the row distance in the unreconstructed Te surface. The larger scale image reveals the overall disordered surrounding of that region. Further large scale images showing more of the disorder are found in the appendix (Fig.~\ref{fig:2x2fig_app}). The disorder could either be a result of leftover surface contamination such as oxides or consist of amorphous Te.

\subsection{Sample \protect\SA: $4\times3$}
% lattice: 4.46, row: 3.86 ,3x4: 7.72 
\begin{figure}%
\includegraphics[width=.95\columnwidth]{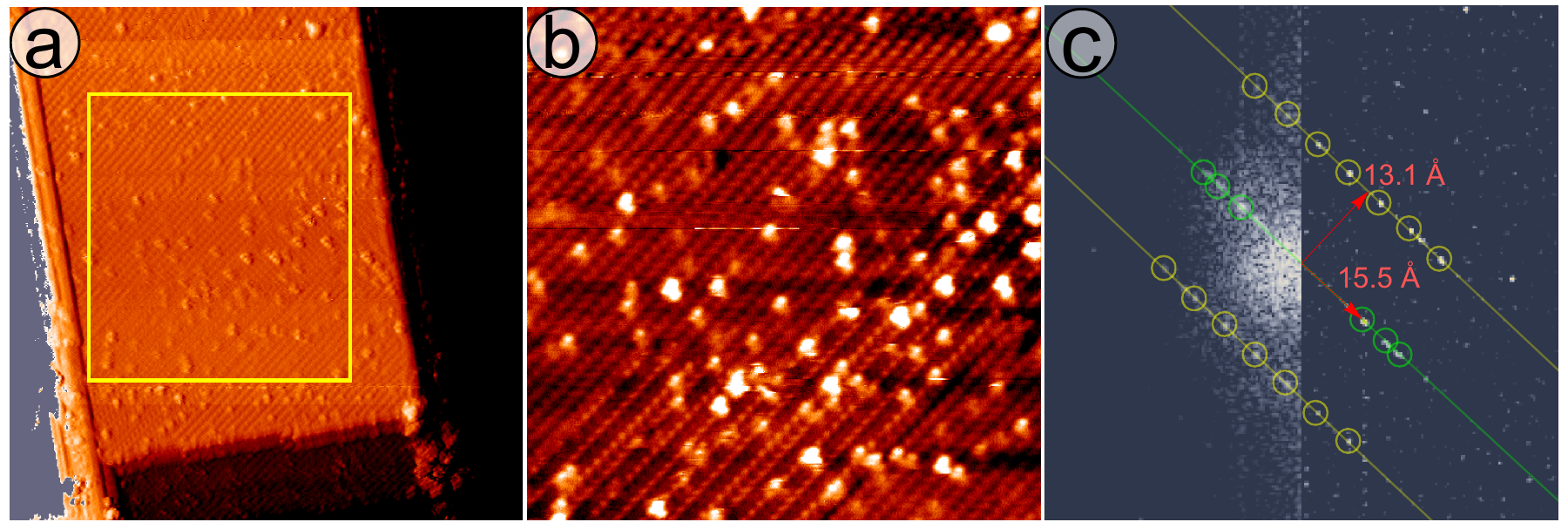}
\caption{\CO (a) Example of the $4\times3$ reconstruction found on sample \SA. (b) Image of the terrace only (Yellow box in (a)). (c) FFT of (b). (Imaging parameters: (a) $110\times110$~\nms, $\Vb=3.5$~V, $I=20$~pA, (b) $55\times55$~\nms, $\Vb=3.3$~V, $I=20$~pA)}\label{fig:3x4fig}%
\end{figure}
\begin{figure}%
\includegraphics[width=.95\columnwidth]{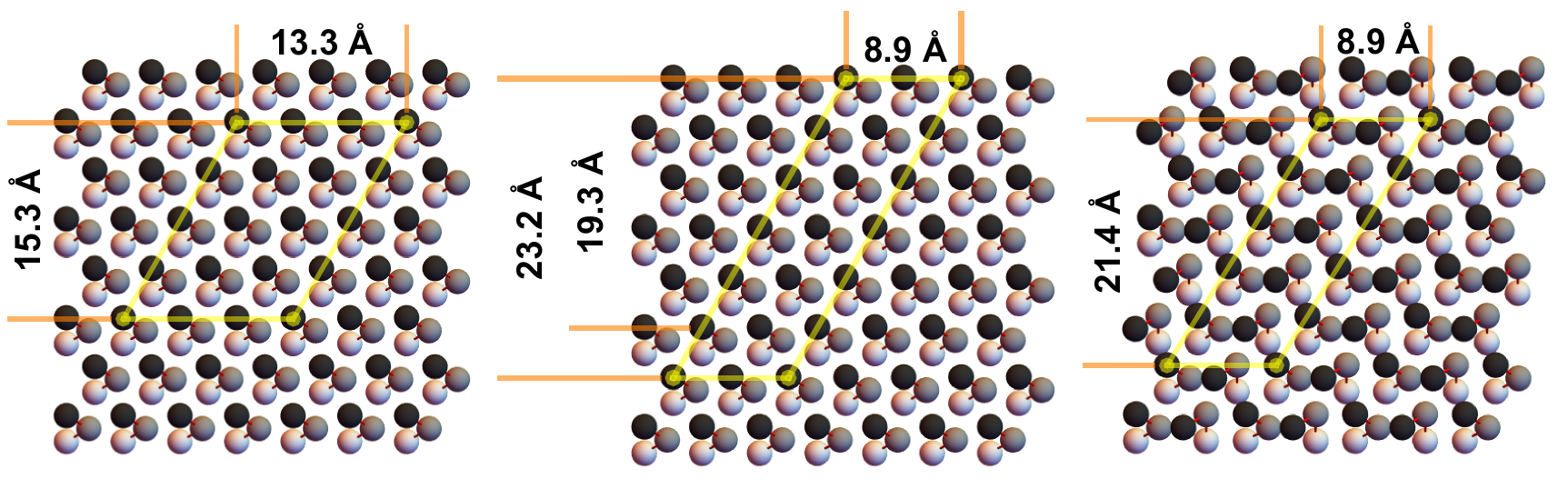}
\caption{\CO Models for the $4\times3$ \hl{(left)}, $5\times2$ \hl{and} $6\times2$ \hl{(middle)}, and a special $6\times2$ \hl{(right)} surface reconstruction. For the latter every second row of Te columns is rotated by $60^\circ$ clockwise  (see section \ref{sec:2x6}). The nominal lattice distances expected in FFT at a $90^\circ$ angle are given.}\label{fig:model1}%
\end{figure}

The $4\times3$ reconstruction was found in several areas on sample \SA\ after the accidental sublimation event and subsequent UHV preparation cycles. Fig.~\ref{fig:3x4fig} (a) and (b) show a larger terrace. From the Fourier transform of (b) (Fig.~\ref{fig:3x4fig} (c)) we derive distances of 15.5~\AA\ and 13.1~\AA\ at a relative angle of 90$^\circ$ which closely matches the expected values of a $4\times3$ reconstruction (15.4~\AA\ and 13.1~\AA, 90$^\circ$, Fig. \ref{fig:model1}). The longer step edges of the reconstructed terraces form 90$^\circ$ angles which was an unexpected feature on this surface. Fig.~\ref{fig:3x4fig} (b) also shows, besides ad-atoms, the intricacy of the surface reconstruction. Some of the atomic size surface structures appear elongated at two different angles while others appear spherical. This excludes the possibility of a tip artifact as the source. A second example of a smaller terrace found in a different area is shown in the appendix (Fig.~\ref{fig:3x4fig_app}). A closer examination will be left for later. 

\subsection{Sample \protect\SA: 1~\AA\ step heights: 60$^\circ$ rotated columns. $6\times2$ reconstruction with a twist.}
\label{sec:2x6}

\begin{figure}%
\includegraphics[width=.60\columnwidth]{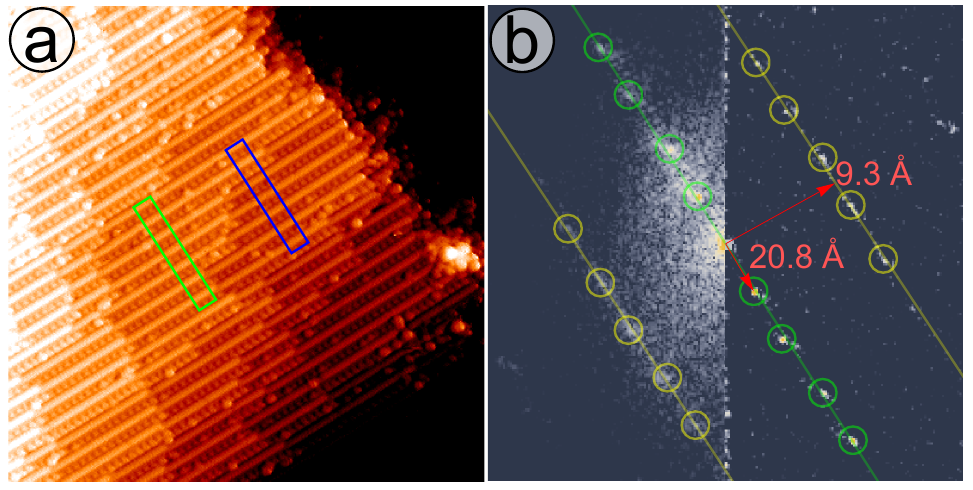}%
\hfill\includegraphics[width=.38\columnwidth]{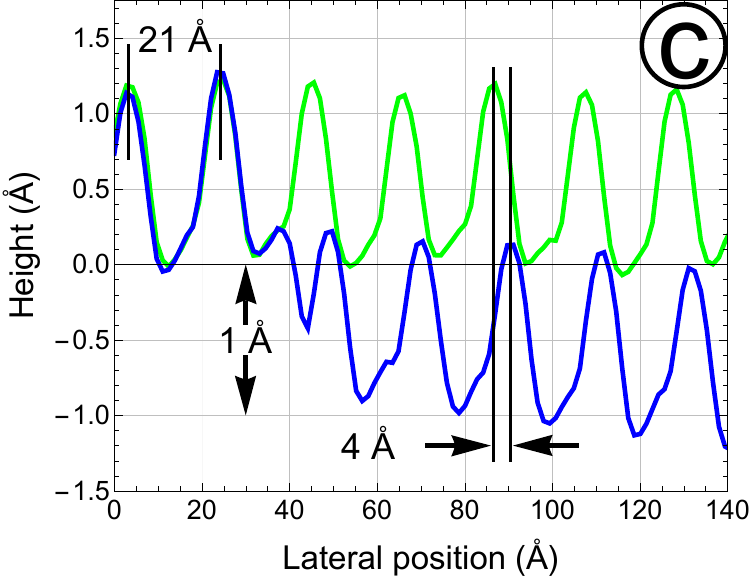}
\caption{\CO a) Striped reconstruction showing step heights of 1~\AA\ as demonstrated by the cross sections in (c). \hl{The sections were taken along the long side of the respective rectangle marked in (a) from the top, left to the bottom right, and averaged along the short side.} Imaging parameters: $55\times55$~\nms, $\Vb=-3.0$~V, $I=20$~pA. b) FFT of (a) with a long period of 20.8~\AA\ and short one of 9.3~\AA\label{Fig:5x2:2}}%
\end{figure}

Figure~\ref{Fig:5x2:2} shows an area of terraces with a surface reconstruction of bright stripes. This area poses two problems when trying to explain the structure in terms of the established Te lattice constants. First, the surface steps show a height of only about 1~\AA\ instead of the expected $c/3=2.0$~\AA. The graph in Figure~\ref{Fig:5x2:2} demonstrates this by directly comparing two cross sections that start at the same row on the same terrace. While one (green) remains on the terrace, the other (blue) crosses a step edge to a lower lying terrace 1~\AA\ below. Second, the periodicity measured by FFT is 9.3~\AA\ and 20.8~\AA. As shown in Fig.~\ref{fig:model1}, the expected values would be 8.9~\AA\ and 19.3~\AA\ or 23.2~\AA\ for the $5\times2$ or $6\times2$ reconstruction, respectively. The line section confirms 21~\AA\ as the line to line distance. it also shows a uniform ${\sim}4$~\AA\ shift of the bright rows across steps. While the small deviation of 9.3~\AA\ {\em vs} $2\cdot a_\mathrm{Te}=8.9$~\AA\ of 4\% is an acceptable difference for an STM measurement, a deviation of either 1.5~\AA\ ($5\times2$) or -2.4~\AA\ ($6\times2$) is too large and thus needs to be explained. \hl{We can exclude STM artifacts such as double tip imaging or a miscalibration of the scanner. Neither the higher step on the right side nor the higher particle show obvious artifacts (see also Fig~\ref{Fig:sP3D5}) and the scanner calibration was confirmed whenever the tip was cleaned on Ag(111).}

\begin{figure}%
\includegraphics[width=.95\columnwidth]{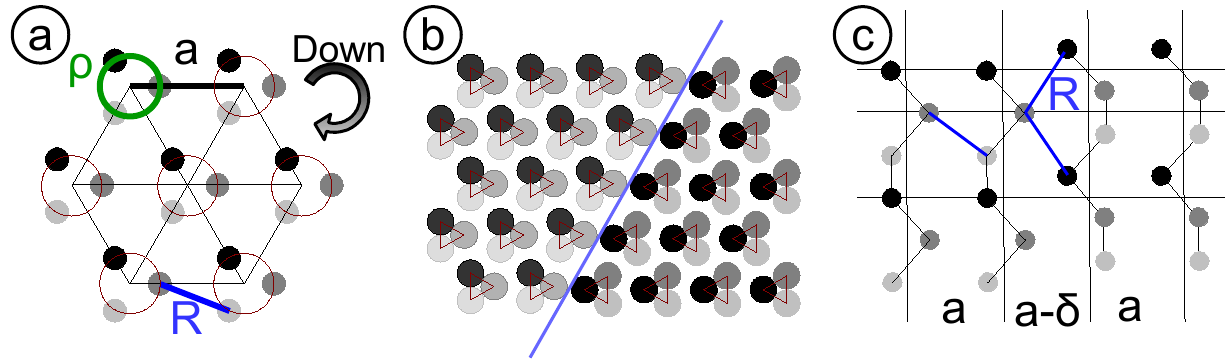}%
\caption{\CO Proposed structure leading to a step height of $\Delta z=c/6=0.99$~\AA\ and a reduction in row distance of $\delta=0.26$~\AA. a) Regular Te structure with lattice constant $a$ and column neighbor distance $R$ indicated. b) Schematic top view of rotational defect along blue line. c) Side view of defect. To maintain $R$ the columns are shifted up by $c/6$ and moved closer by $\delta$. \hl{Thus, such a defect could reduce compressive strain.}}\label{Fig:1Asolve}%
\end{figure}
The observed step height can be construed by introducing a special kind of defect: allowing the Te helices across the step to `unscrew' by an angle of $60^\circ$. The situation is schematically depicted in Fig.~\ref{Fig:1Asolve}. Instead of one atom facing the gap, atoms in neighboring helices across the fault line face each other. We assume that despite this change the Te helices remain undistorted due to the strong covalent bonds, and the distance between nearest atoms in adjacent helices are kept at their nominal value of $R=3.49$~\AA. The one atom facing two atoms in the next column has to sit vertically half way between those two and vice versa (Fig.~\ref{Fig:1Asolve}c). This symmetry demands a shift of rotated helices up by $\Delta z=c/6=0.99$~\AA\ and, to maintain the value of $R$, geometry demands to reduce the distance across the line defect to $a_{60^\circ}=a_\mathrm{Te}-\delta=\sqrt{R^2-(c/2)^2}+2\cdot\rho=4.20$~\AA\, therefor $\delta=0.26$~\AA. This type of defect should only occur along a line of Te helices forming a domain boundary and not for a single column. Obviously, this slightly shrinks the crystal perpendicular to that domain boundary and thus could reduce external strain. 

This defect structure can also help to explain the distances measured in FFT of the image shown in Fig.~\ref{Fig:5x2:2}. Assuming the $60^\circ$ rotation from one row to the next continues in one direction a natural period of 6 appears due to the orientation of the dangling bond (Fig.~\ref{fig:model1}) suggesting a $6\times n$ reconstruction. The periodicity of the structure is $6\cdot a_{\mathrm{r},60^\circ}=21.4$~\AA\ which matches well with the observed value of 20.8~\AA\ (2.8\% error). $a_{\mathrm{r},60^\circ}$ is the reduced row distance of $a_{\mathrm{r},60^\circ}=\cos(32^\circ)\cdot a_{60^\circ}=3.56$~\AA. The angle of $32^\circ$ instead of $30^\circ$ could be a result of a slight lattice distortion (see \ref{app:2x6} Fig.~\ref{Fig:moddist}). If consecutive rows kept shifting vertically by $\Delta z$ an incline of $\arctan\left(\Delta z/a_{60^\circ}\right)=15.2^\circ$ is incurred. A ${\sim}1$~\AA\ step could be introduced by skipping one rotation. Unfortunately this only works properly in one lattice direction and not for both step direction observed in Fig.~\ref{Fig:5x2:2} simultaneously. Since atoms in adjacent columns would be pushed closer together (see \ref{app:2x6} Fig.~\ref{Fig:modr6062}) perpendicular steps would induce strain.
As a remedy we propose a surface along a horizontal plane perpendicular to the columns (see Appendix Fig.~\ref{Fig:modr606}) leading to a buckled surface. The surface can further reconstruct due to the dangling bonds and thus maintain the six-fold row spacing at $6\cdot a_{\mathrm{r},60^\circ}=21.4$~\AA. This structure requires a different approach to generate ${\sim}1$~\AA\ high steps by removing every second atom on the lower terrace (see \ref{app:2x6} Fig.~\ref{Fig:modr606}). The steps could follow any direction, since no dislocation line is needed, but it would likely be constrained by the surface reconstruction. A step also leads to a slight shift of the reconstruction by ${\sim}4$~\AA\ as was observed in our data (plot in Fig.~\ref{Fig:5x2:2}). \hl{In summary (see Tab.~\ref{tab:dist}), we assume that the Tellurium columns continuously or alternating clockwise/counterclockwise rotate by $60^\circ$ along a (1000) direction (Fig.~\ref{Fig:modr606}). Either case leads to a compression of $7.8\%$, while the surface remains orientated along (0001).}

If the suggested structure is a common feature in cut and polished Te single crystals it might be observable in X-ray studies especially under uniaxial pressure in the (0001) direction. Even a high enough density of $60^\circ$ domain walls might be picked up as the appearance of Bragg rods, similar to defects detected in colloids \cite{doi:10.1021/la900983v}. An X-ray study of Te powder\cite{doi:10.1063/1.1696895} found an undetermined structure in a pressure range of $40-70$~kbar which might be indicative of the proposed structure.

\begin{figure}%
\includegraphics[width=.95\columnwidth]{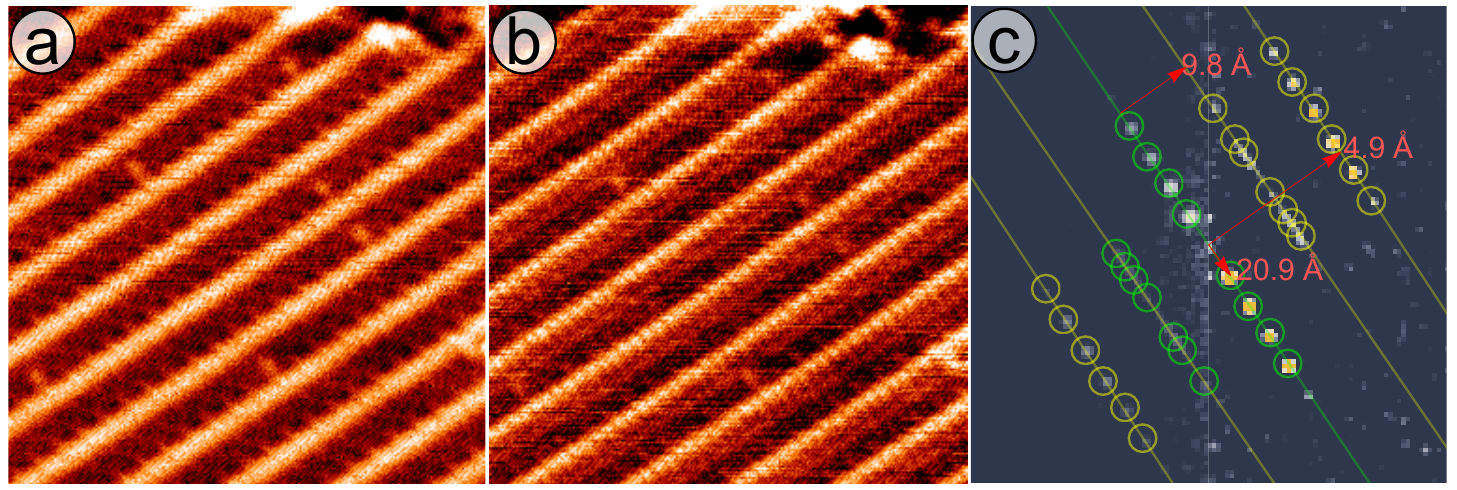}
\caption{\CO a),b) High resolution image of the $60^\circ$ rotational $6\times 2$ reconstruction at two different bias voltages. c) FFT of b) with marked striped, and atomic periodicity. (Imaging parameters: (a) $18\times18$~\nms, $\Vb=1.3$~V, $I=30$~pA, (b) $18\times18$~\nms, $\Vb=1.1$~V, $I=30$~pA)}\label{Fig:5x2:1}%
\end{figure}
In different areas on the sample surface we were able to measure the $60^\circ$ rotational $6\times 2$ reconstruction with higher resolution. Figure~\ref{Fig:5x2:1} shows two images taken at slightly different bias voltages. Image (a) taken at 1.3~V shows the prominent row structure with periodic appendices ($P=2\cdot a_\mathrm{Te}$) and sporadic atom-sized interstitials. At 1.1~V (b) a faint atomic structure with the lattice spacing of tellurium starts to appear on top of the rows. Imaging at lower bias voltage proved unfeasible. The FFT derived distances of the surface reconstruction were 20.9~\AA\ and $4.9$~\AA. The line like feature in \ref{Fig:5x2:1} c) corresponds to a distance of $d=2\cdot a_\mathrm{Te}$. These numbers again match well the proposed $60^\circ$ rotational $6\times 2$ reconstruction (21.4~\AA, $2\cdot 4.46$~\AA, see Fig. \ref{fig:model1}). This data in conjunction with \hl{density functional theory (DFT)} calculation might elucidate the surface reconstruction formed in this area.

\subsection{Sample \protect\SB}

\begin{figure}%
\includegraphics[width=.60\columnwidth]{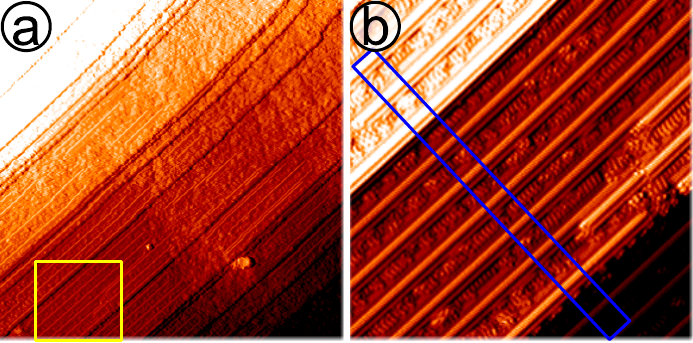}%
\hfill\includegraphics[width=.38\columnwidth]{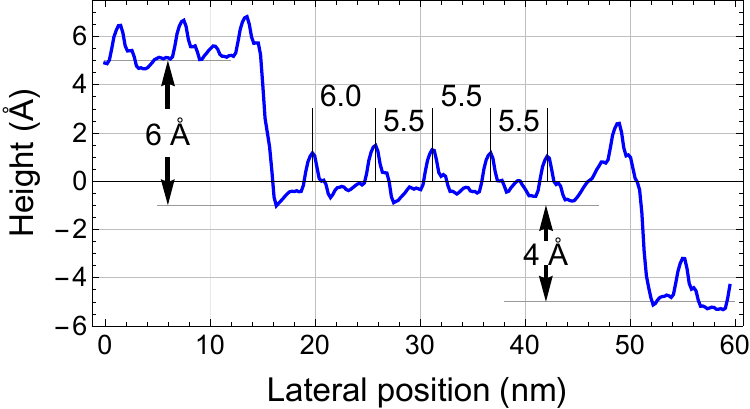}
\caption{\CO Early images of the typical ordered surface on sample \SB. The terraces show rows of atoms at uneven spacings of $5-6$~nm. The step heights in the cross sections are 6~\AA\ and 4~\AA. \hl{The section was taken along the long side of the rectangle marked in (b) from the top, left to the bottom right, and averaged along the short side.}(Imaging parameters: (a) $220\times220$~\nms, $\Vb=1.8$~V, $I=30$~pA, (b) $55\times55$~\nms, $\Vb=1.2$~V, $I=40$~pA)}\label{Fig:complex1}%
\end{figure}
Sample \SB\ was treated more carefully during sputtering and heating cycles. The surface remained covered with loose debris to various degrees even after repeated rounds of sample preparation. This debris easily contaminated the tip and was unlikely to be swept aside while scanning. The prominent ordered feature observed in the clean areas were aligned rows of atoms -- often found as double rows -- with a complex atomic structure in between. Fig.~\ref{Fig:complex1}a) shows an early example of a stepped area. The bottom left corner appears clean and Fig.~\ref{Fig:complex1}b) shows a zoomed in image. The averaged cross section reveals a step height of ${\sim}6$~\AA\ and ${\sim}4$~\AA, respectively. The line structures are unevenly spaced at intervals of $5-6$~nm with an apparent height of ${\sim}1$~\AA. 

\begin{figure}%
\includegraphics[width=.60\columnwidth]{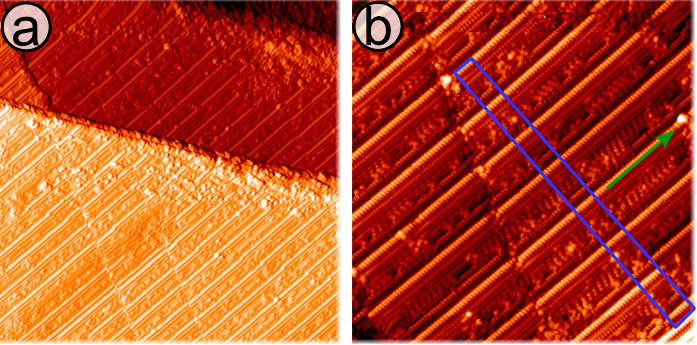}%
\hfill\parbox[b]{.38\columnwidth}{\includegraphics[width=.33\columnwidth]{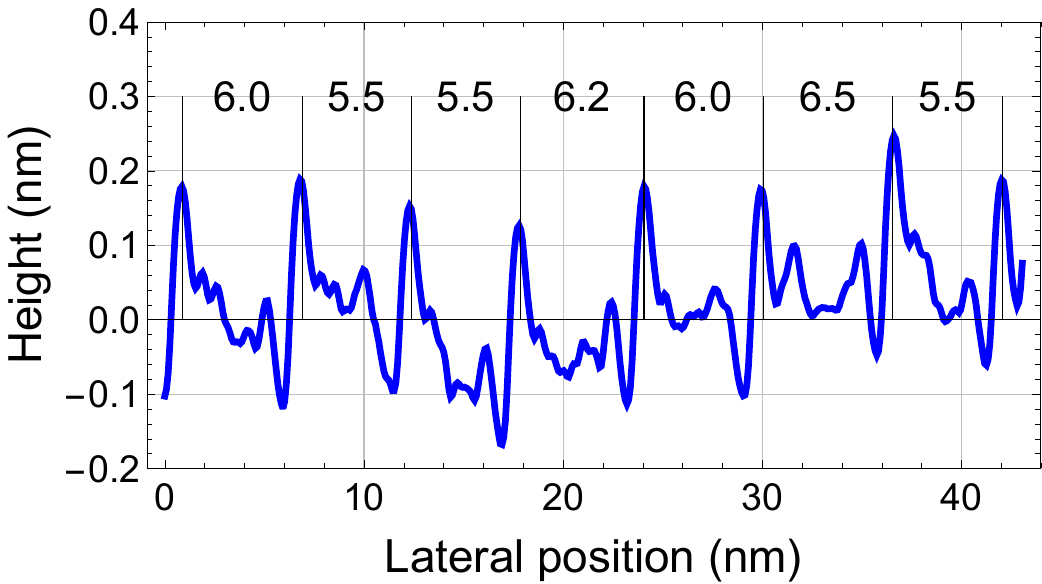}
\includegraphics[width=.33\columnwidth]{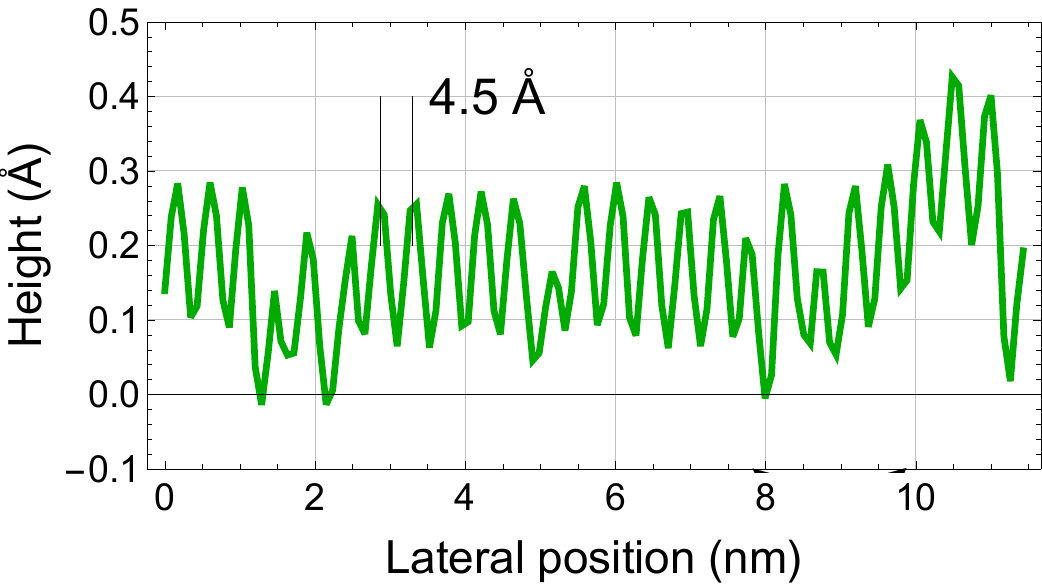}}
\caption{\CO a) Second example of the row like surface reconstruction. b) Atomically resolved area showing the row texture. The cross section reveals an uneven row spacing and an atomic spacing equal to the Te lattice constant along the rows. \hl{The section was taken along the long side of the rectangle marked in (b) from the top, left to the bottom right and averaged along the short side.}(Imaging parameters: (a) $110\times110$~\nms, $\Vb=1.6$~V, $I=30$~pA, (b) $44\times44$~\nms, $\Vb=0.8$~V, $I=40$~pA)}\label{Fig:complex2}%
\end{figure}

\begin{figure}%
\includegraphics[width=.95\columnwidth]{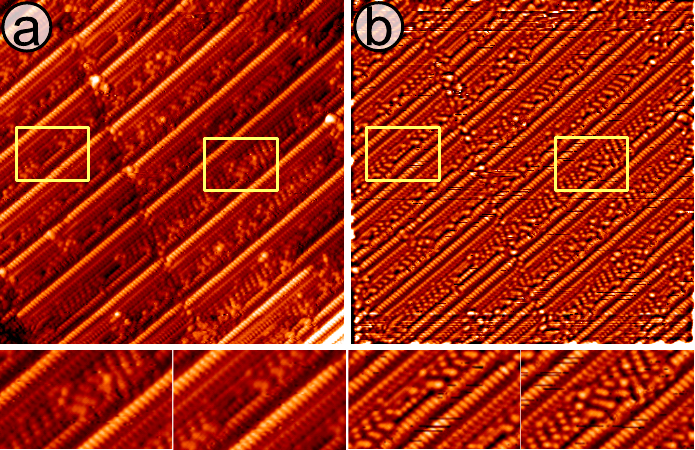}%
\caption{\CO a) The same image as Fig.~\ref{Fig:complex2}b). b) high pass filtered version of a), highlighting the atomic structure. Two selected regions marked in a) and b) are enlarged for emphasis. (Imaging parameters: $44\times44$~\nms, $\Vb=0.8$~V, $I=40$~pA)}\label{Fig:complex3}%
\end{figure}

Figure~\ref{Fig:complex2} shows a representative, mostly clean area from a later preparation. The row structure is similar to Fig.~\ref{Fig:complex1} but the surface steps run at ${\sim}120^\circ$ angles with respect to the rows rather than at ${\sim}90^\circ$ angles. Image \ref{Fig:complex2}b) clearly shows the atomic structure throughout with only minimal indications of tip artifacts appearing at higher particles. The averaged cross section across the rows indicates a similar uneven spacing as in Fig.~\ref{Fig:complex1}. We assume that the spacing generally falls between 13 and 17 Te lattice constants. The section along the rows shows atomic resolution with a period equal to $a_\mathrm{Te}=4.5$~\AA. In FFT (Appendix, Fig.~\ref{Fig:sifft1}) we observe densely spaced diffuse points along a line through the origin and at parallel lines spaced $a_\mathrm{Te}$ and $2\cdot a_\mathrm{Te}$ owing to the randomness of the surface atoms.
Figure~\ref{Fig:complex3} shows image \ref{Fig:complex2}b) along with a high pass filtered version and two enlarged areas to highlight the complexity of the atomic reconstruction. Although the structures appear random at first glance they mostly consist of lines of atoms along three directions with ${\sim}120^\circ$ angles. Furthermore, the shorter rows are aligned over larger distances, indicating that the ad-atoms are tied to the underlying Te lattice positions.

We never observed a $2\times 1$ reconstruction on sample \SB\ or on sample \SA\ for that matter. In light of the early LEED experiments showing predominantly a $2\times 1$ phase, it may be possible to arrive at better reconstructed surfaces with an increased number of cleaning cycles. Given the sensitive nature of Te, however, the question may be asked if even low energy electrons in a LEED experiment provide sufficient energy to restructure the surface. \hl{While it is true that electric fields and current densities are higher in STM than in LEED experiments the affected area is nanometers in size. This makes local changes (e.g. transferring Te to the tip) more likely in STM, while larger scale changes could conceivably happen in LEED experiments. Furthermore, the STM measurements were carried out at a temperature of $T=77$~K reducing the chance of a large-scale change by a local probe.}

\hl{There is a connection between the row structure of the $2\times 6$ reconstruction of sample \SA\ and the row structures on sample \SB. First, along the rows, atomic corrugation with the Te lattice constant is visible (Fig.~\ref{Fig:5x2:1} (b) and Fig.\ref{Fig:complex2}). Second, the rows are shifted by $\sim 4$~\AA\ when crossing a 1~\AA\ high step. The step height of the diagonal line on sample \SB\ is hard to confirm precisely due to the irregular surface structure. As such, the rows could form the basis for a $1\times 2$ reconstruction.}

\subsection{STS results}

\begin{figure}%
\includegraphics[width=.95\columnwidth]{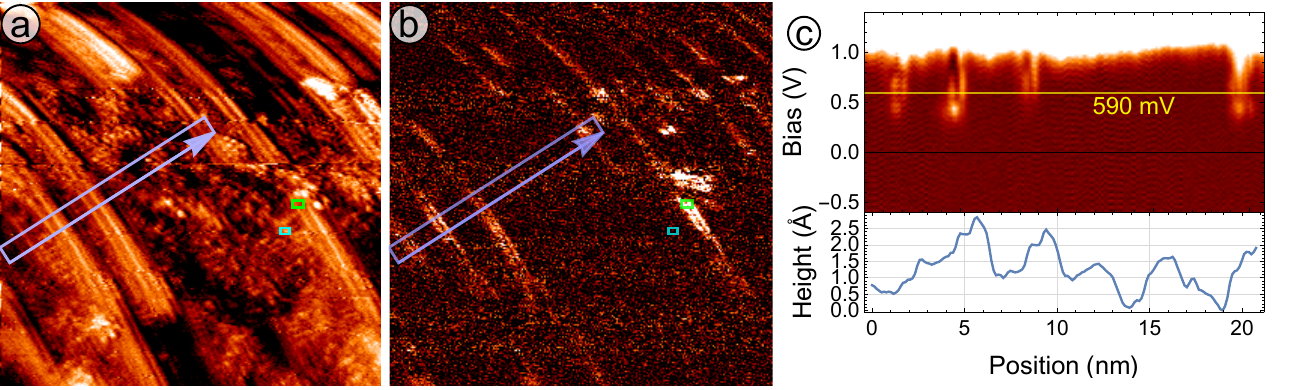}%
\caption{\CO Topography (a) and STS slice at 590~mV (b). The atom rows show up bright at the selected voltage which is also apparent from the cross section (c). The later was averaged across the blue box and plotted as indicated by the arrow. The green and cyan box mark the source region for the spectra shown in Fig.~\ref{Fig:STS3}. (Imaging parameters: $33\times33$~\nms, $\Vb=1.4$~V, $I=100$~pA, $V_\mathrm{mod}=10$~mV)}\label{Fig:STS2}%
\end{figure}
\begin{figure}%
\includegraphics[width=.95\columnwidth]{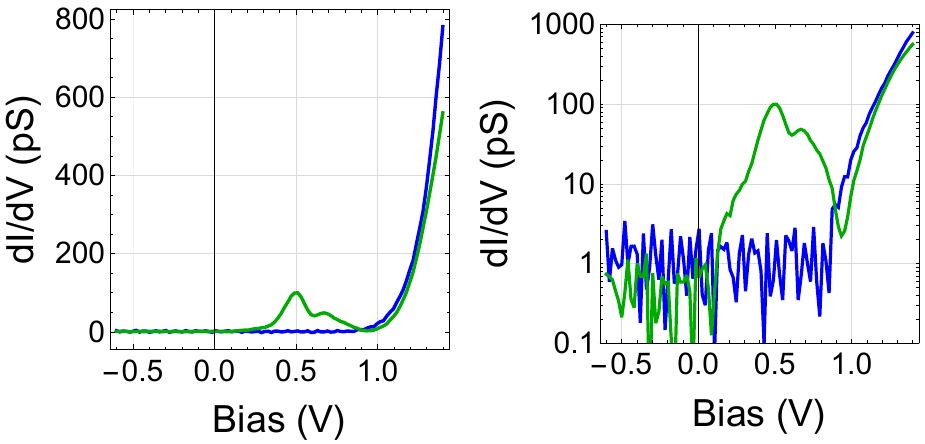}%
\caption{\CO Comparison of averaged STS curves on the atomic rows (green square in Fig.~\ref{Fig:STS2}) and in the space in between (cyan square) on a linear and logarithmic scale. The atomic rows show a clear peak at about 500~mV.}\label{Fig:STS3}%
\end{figure}

\begin{figure}%
\includegraphics[width=.95\columnwidth]{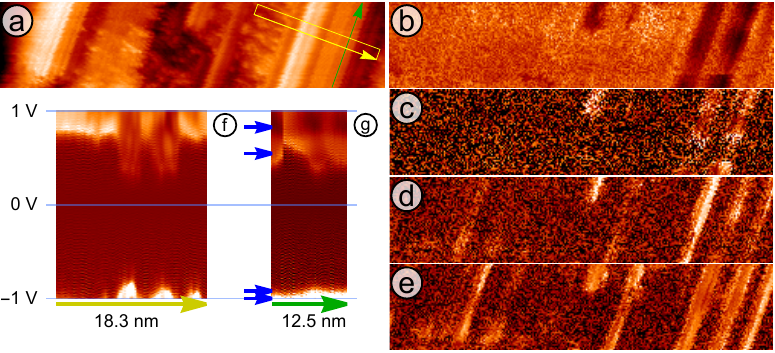}%
\caption{\CO Topography (a) alongside four slices through the simultaneously acquired STS map (b-e) at bias voltages of 827~mV, 545~mV, -920~mV, and -1000~mV, respectively. f) Averaged STS cross section perpendicular to the atomic rows, following the yellow box in a). g) STS cross section following the green line in along one of the rows. The blue arrows mark the energy of the four slices. The data was taken in the area shown in Fig.~\ref{Fig:complex1}. (Imaging parameters: $54$~nm$\times12$~nm, $\Vb=1.0$~V, $I=40$~pA, $V_\mathrm{mod}=10$~mV)}\label{Fig:STS1}%
\end{figure}

We were able to obtain several scanning tunneling spectroscopy (STS) maps on sample \SB\ using a lock-in amplifier to measure \didv\ directly. The data shows a gap around 0~V with a width of about $1.5$~eV \hl{(see Appendix Fig.~\ref{Fig:stsgap})}. This is larger than the expected value of $0.4$~eV which we attribute to a Te contamination of the tip. The most prominent features are in-gap state located at the reconstructed atomic rows, while the space in between remains uniform within our chosen bias range. We verified this in several different regions after different sample preparation steps of sample \SB. Each time the tip was tested for contamination on an Ag(111) single crystal. The tip was cleaned until we observed the usual Ag spectrum before returning to the Te sample. Despite this effort we likely contaminated the tips again while searching for a suitable area to obtain STS maps. Figure \ref{Fig:STS2} shows one such example. The image distortion is due to piezo creep owing to the overall measurement time of 5 days. Figure \ref{Fig:STS2} a) shows the topography and b) an STS slice at 590 mV. The bright in-gap states in b) are tied to the atomic rows on the surface, albeit slightly shifted to the left. This is evident from Fig.~\ref{Fig:STS2} c) which compares an averaged STS cross section (blue box in Fig.~\ref{Fig:STS2}) to the topography. The in-gap states maximum appears to shift to a minimum voltage and back when moving across the topographic feature. This gives the states a split appearance in c).

Figure~\ref{Fig:STS3} shows a comparison of averaged STS spectra obtained on top of the rows with spectra of the space in between. The row-bound state is clearly visible in the green curve and absent in between (blue), even when plotted on a logarithmic scale. The shoulder of the peak at the high voltage side results from averaging over a small area. 

A second example (Fig.~\ref{Fig:STS1}) clearly shows variations of the in-gap state along and across the atom rows. The data set was taken in an area similar to Fig.~\ref{Fig:complex2} and processed to remove a slight artificial skew due to piezo creep. Additionally, it was normalized by $I/V$ (see \ref{app:procsts}). Unfortunately, the tip seems elongated in a direction perpendicular to the atom rows, leading to a doubling artifact in topography as well as STS. Alongside the topography (Fig.~\ref{Fig:STS1} a), four STS planes (b-e) at different bias voltage levels and two cross-sections -- one across (f) and one along (g) the rows -- are shown. Across the rows the spectroscopy again shows a state moving in and out of the gap. Due to the larger voltage range compared to Fig.~\ref{Fig:STS2} it can be seen simultaneously for filled and empty states i.e negative and positive bias, respectively (Fig.~\ref{Fig:STS1} f). In b) and e) it leads to a split appearance of the STS peak at the row positions. Additionally, section (g) as well as image (b) show a modulation along the atom rows most prominent at $\approx 800$~mV. This indicates a more complex electronic structure than a state bound to a single atom like e.g a dangling bond. 

\section{Conclusion}

Measuring Te(0001) with STM at 77~K we found a more complicated surface structure than early LEED experiments indicated. We never observed the $2\times1$ reconstruction predominantly found by LEED. One possible explanation would be that the LEED electron beam provides enough energy to locally restructure the surface. A new compressed $6\times 2$ reconstruction was discovered. The observed step height and surface periodicity could be explained by introducing sustained $60^\circ$ rotation of the Te columns from row to row. It is possible that this structure was induced by strain during the annealing cycle of the sample preparation which could be tested using DFT calculations. We found our second sample to be less ordered. The dominant surface features were lines of atoms with an inter-atomic spacing of $a_\mathrm{Te}$. The structures in between the lines appears random but still bound to the Te lattice positions. It is possible for the observed atomic rows to be precursor to the $2\times1$ reconstruction if their density increases. Finally, our preliminary STS data show an extended electronic state bound to atomically resolved rows. This state might develop into a 2D surface state with increased row density. 

\section{Acknowledgment}
\if\anonymous0
We would like to thank Ian Appelbaum (UMD) for support and useful discussions. The Laue X-ray data was taken by Dr.\ Nicholas Butch at NIST, Gaithersburg, Maryland (USA). Additional funding was provided by the Office of Naval Research, grant N000141712994.
\else
Withheld for double blind review.
\fi

\bibliographystyle{elsarticle-num}
%\bibliographystyle{apsrev4-2}
%\bibliography{../software,../Te,../ourpapers,../STM,../CoulombBlockade,../ZBCP,../bibliography}
\bibliography{Tellurium}
\newpage

\appendix
\section{Laue X-ray diffraction}
\label{app:Laue}
\begin{figure}%
\includegraphics[width=.75\columnwidth]{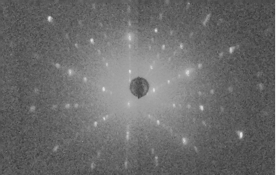}
\caption{\CO Laue X-ray diffraction pattern of one of our cut and polished (0001) tellurium crystals.}\label{fig:laue_app}%
\end{figure}

Fig.~\ref{fig:laue_app} shows the image of a Laue X-ray pattern of one of our cut tellurium (0001) crystals. The data was taken by Dr.\ Nicholas Butch at NIST, Gaithersburg. The image is consistent with Fig.~3 of \cite{ELAZAB19751} which gives us confidence in our crystal quality, crystal cutting direction and the surface polishing process.

\section{Fast Fourier Transformation and processing}
\label{app:FFT}

\begin{figure}%
\includegraphics[width=.95\columnwidth]{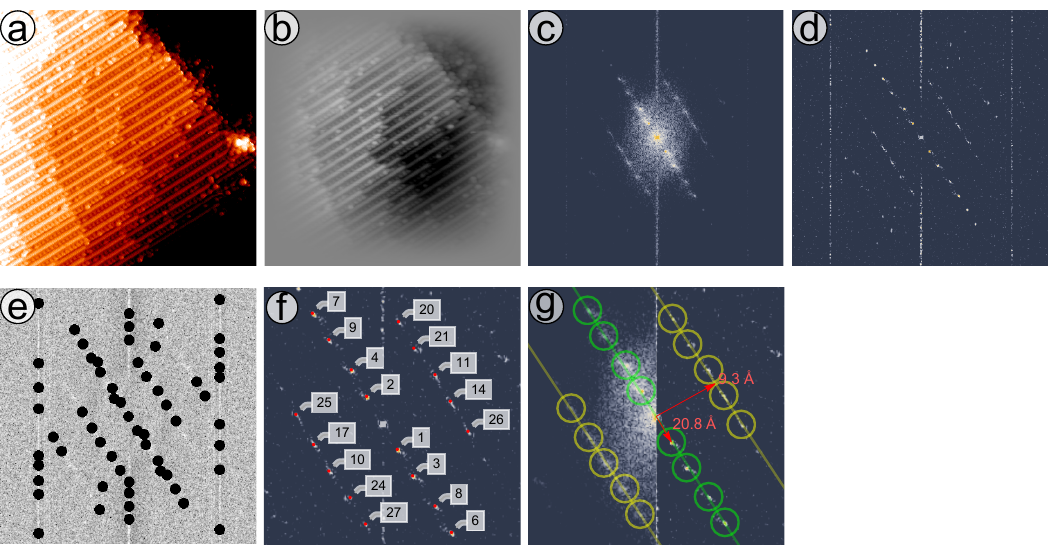}%
\caption{\CO (a) Topography, same as Fig.~\ref{Fig:5x2:2} a). (b) Hann window applied. (c) FFT power spectrum. (d) Low pass filtered FFT image subtracted. (e) Automatic peak detection. (f) Post selection of relevant peaks. (g) Composit FFT (Fig.~\ref{Fig:5x2:2} b)}\label{Fig:appfft}%
\end{figure}

The FFT processing steps are depicted in Fig.~\ref{Fig:appfft}. The FFT of the data where calculated in Mathematica masking the image with a 2D Hann window function to avoid artifacts from the finite image size. To emphasize the relevant FFT peaks in the power spectrum it was found helpful to subtract a low pass filtered version of the spectrum. This produces a better data set than directly applying a high pass filter. From the resulting data set the peak positions are automatically extracted and post selected for relevance. The peak detection simply finds the current maximum, nulls out a small radius around it and repeats until the desired number of points is found. The relevant peaks are grouped and a line is fitted to each group. The lines are parallel and distance of the outside line to the center line is calculated and presented alongside the distance of the nearest maximum on the center line to the FFT center.

\section{Larger context for the 2x2 reconstruction}
\label{app:2x2}

\begin{figure}%
%\parbox[b]{.33\columnwidth}{\includegraphics[width=.135\columnwidth]{2x2small.pdf}
%\includegraphics[width=.135\columnwidth]{2x2fft.pdf}\\
%\includegraphics[width=.3\columnwidth]{2x2medium.pdf}}%
%\parbox[b]{.33\columnwidth}{\includegraphics[width=.32\columnwidth]{2x2larger.pdf}}%
%\parbox[b]{.33\columnwidth}{\includegraphics[width=.32\columnwidth]{2x2big.pdf}}%
\includegraphics[width=.95\columnwidth]{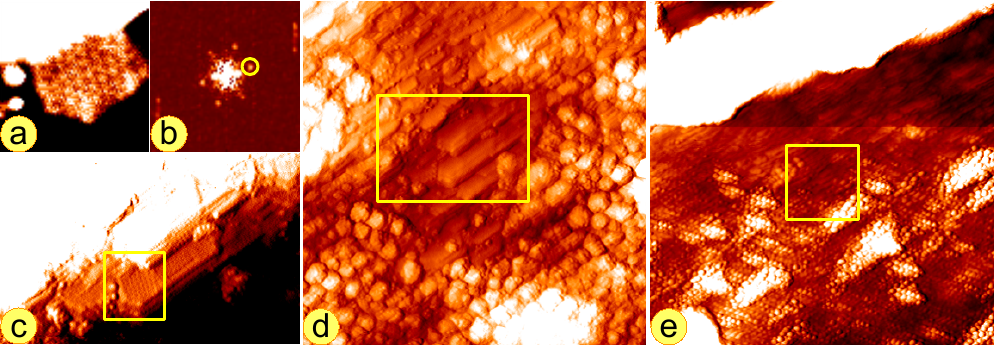}
\caption{\CO (a) Small region showing a $2\times2$ reconstruction. (b) FFT image of (a). The consecutive larger scale images (c-e) reveal that the reconstruction was found on a small hexagonal terrace within a region with no large scale ordering. (Imaging parameters: (a) $10\times10$~\nms, $\Vb=3.5$~V, $I=20$~pA, (c) $55$~nm$\times35$~nm, $\Vb=3.5$~V, $I=20$~pA, (d) $110\times110$~\nms, $\Vb=3.75$~V, $I=20$~pA, (e) $440\times440$~\nms, $\Vb=10$~V, $I=15$~pA)}\label{fig:2x2fig_app}%
\end{figure}

Figure \ref{fig:2x2fig_app} e) shows an extended area were the $2\times2$ reconstruction was observed on sample \SA\ within a small hexagonal terrace amidst apparently unstructured Te. The yellow boxes mark subsequent magnification (d,c,a) where the terrace becomes increasingly apparent. (b) shows the FFT power spectrum of (a).

\section{Second example of the $3\times4$ reconstruction}
\label{app:3x4}

\begin{figure}%
\includegraphics[width=.95\columnwidth]{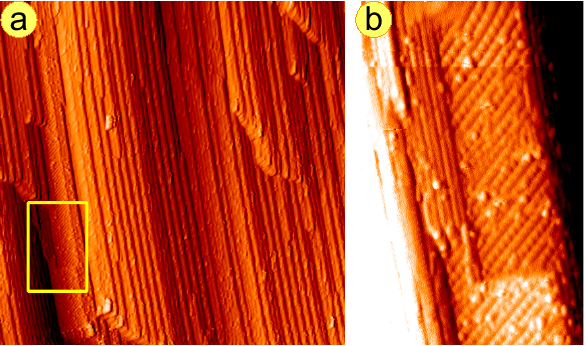}
\caption{\CO Second example of the $4\times3$ reconstruction acquired in a different area on sample \SA\ than the one shown in Fig.~\ref{fig:3x4fig}. (Imaging parameters: (a) $220\times220$~\nms, $\Vb=3.5$~V, $I=20$~pA, (b) $28$~nm$\times55$~nm, $\Vb=3.5$~V, $I=20$~pA)}\label{fig:3x4fig_app}%
\end{figure}

Figure \ref{fig:3x4fig_app} shows a second example of the $3\times4$ reconstruction on sample \SA. (a) shows an area with a high step density. Here, all larger terraces show the signature of the $3\times4$ reconstruction. (b) shows a zoomed in image as indicated by the yellow rectangle in (a). The image contains a downward step with a height of about $2$~\AA. Careful examination shows a lateral shift of the atomic rows across the step. Another interesting feature is the interior $90^\circ$ angle of the step. This enforces the notion that $90^\circ$ is indeed the preferred angle of steps of this reconstruction.

\section{Stick and ball model of the proposed $60^\circ$ rotational $6\times 2$ Tellurium structure}
\label{app:2x6}

\begin{figure}%
\includegraphics[width=.95\columnwidth]{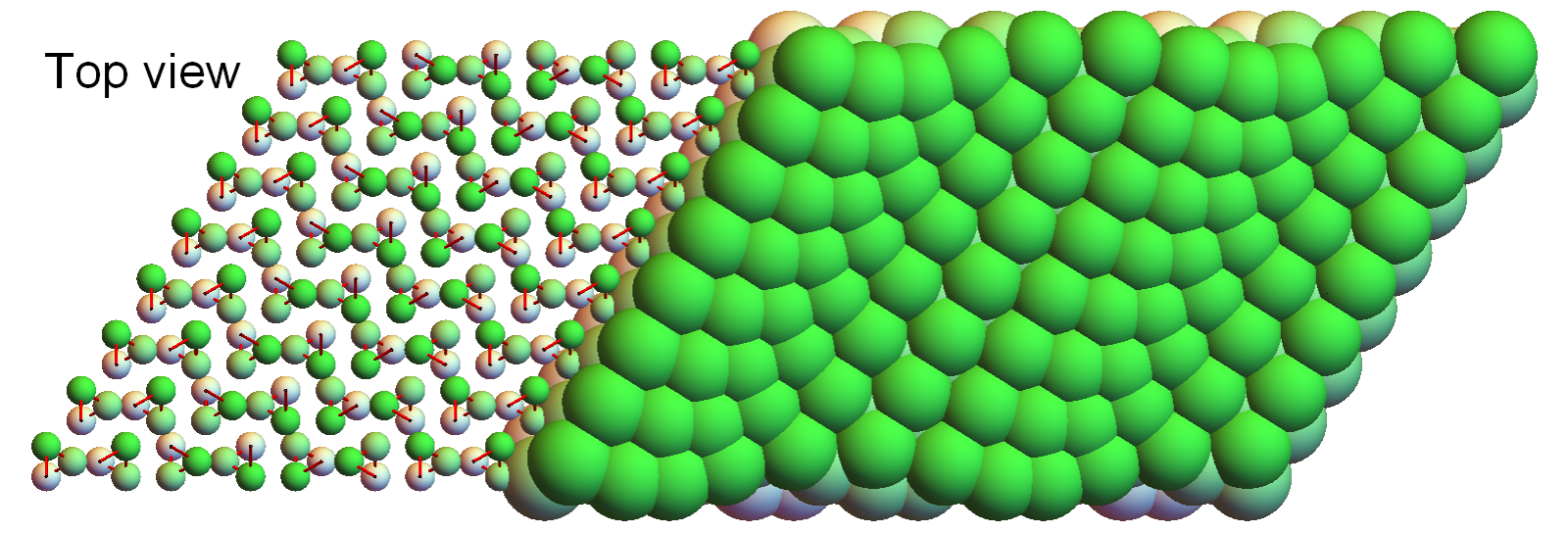}
\includegraphics[width=.95\columnwidth]{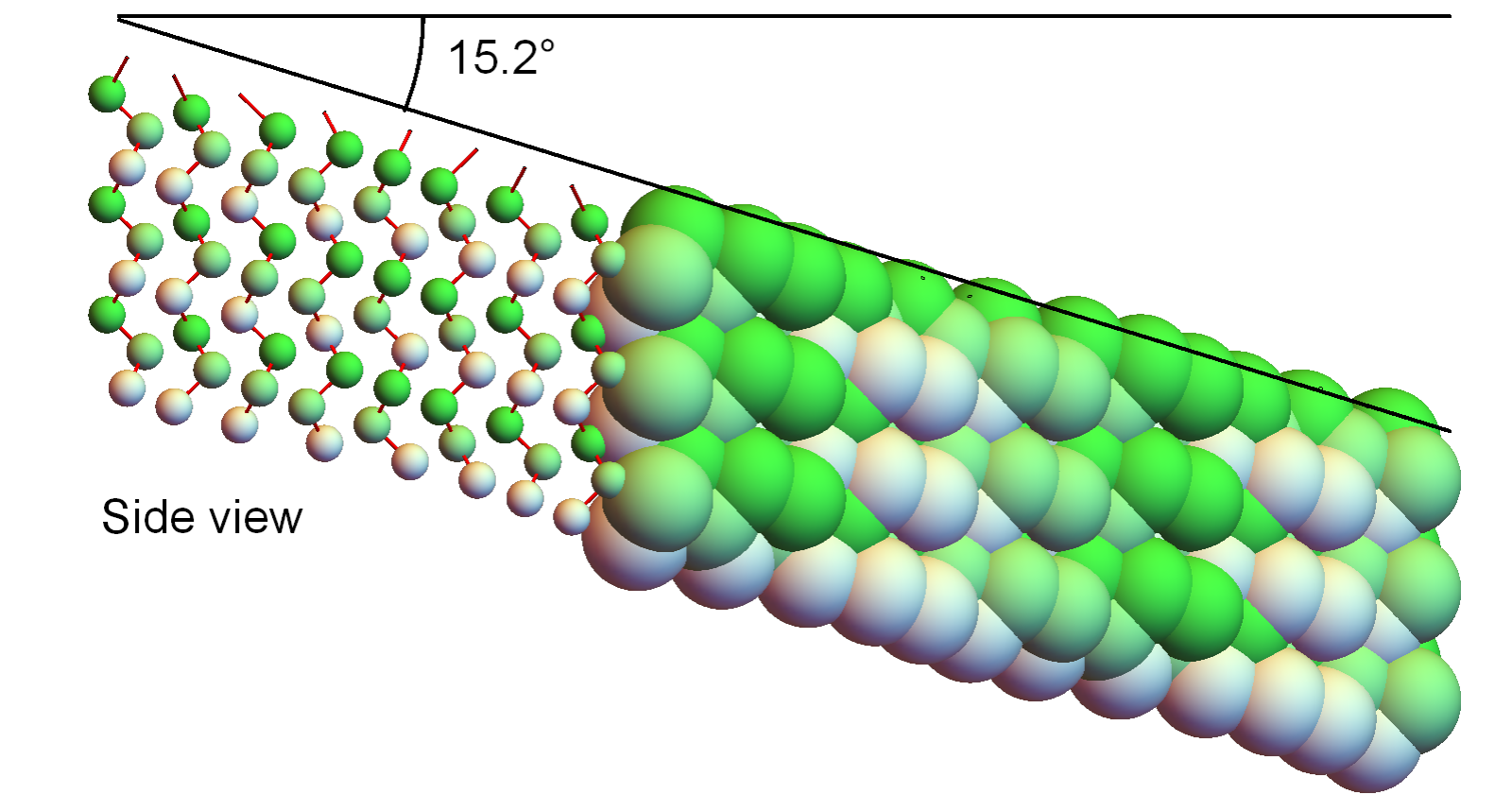}
\caption{\CO Top and side view of a ball and stick model of continuously $60^\circ$ clockwise rotated rows. This creates a surface slope of $15.2^\circ$ with respect to the c-plane but also results in a surface structure with a natural period of 6.}\label{Fig:modr6061}%
\end{figure}

\begin{figure}%
\includegraphics[width=.95\columnwidth]{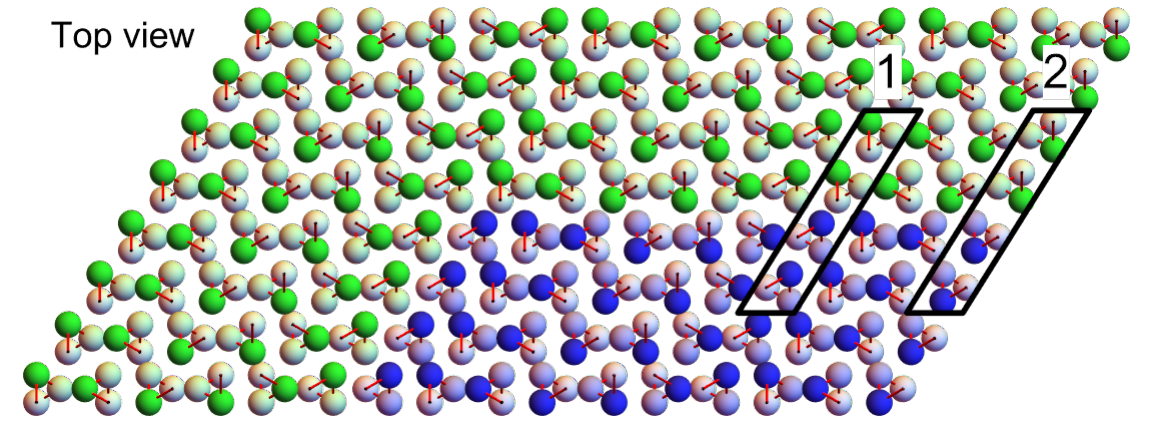}
\includegraphics[width=.95\columnwidth]{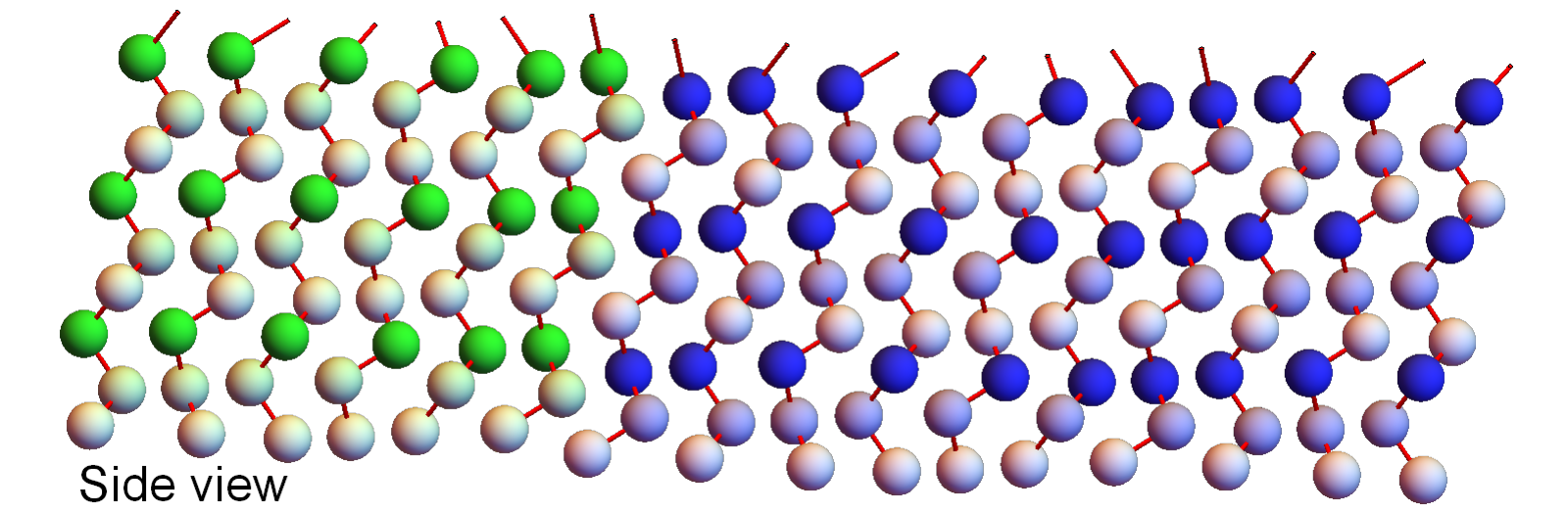}
\includegraphics[width=.125\columnwidth]{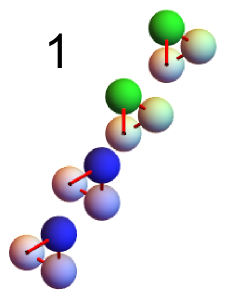}
\includegraphics[width=.2\columnwidth]{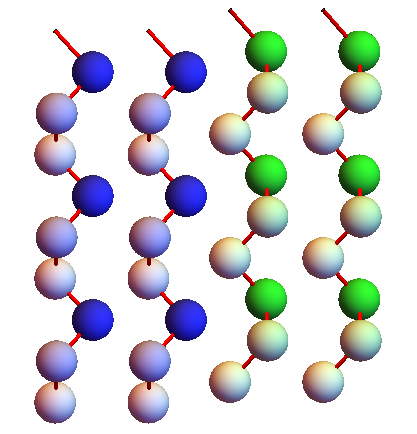}\hfill
\includegraphics[width=.125\columnwidth]{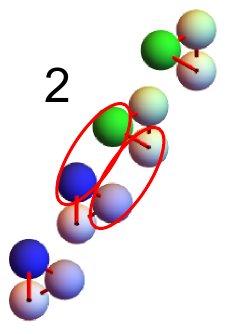}
\includegraphics[width=.2\columnwidth]{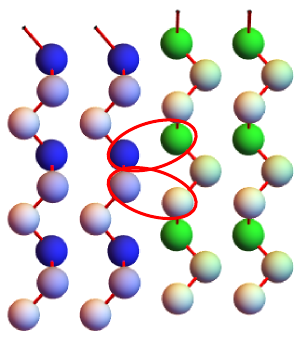}
\caption{\CO Model of a ${\sim}1$~\AA\ step down (green to blue surface) in the continuously rotated structure by skipping one rotation. This also leads to atoms in every second neighboring columns being pushed too close together in the perpendicular direction as shown in the bottom row. The left top and side view is OK. In the right view the atoms facing each other are at the same layer and thus too close.}\label{Fig:modr6062}%
\end{figure}

\begin{figure}%
\includegraphics[width=.95\columnwidth]{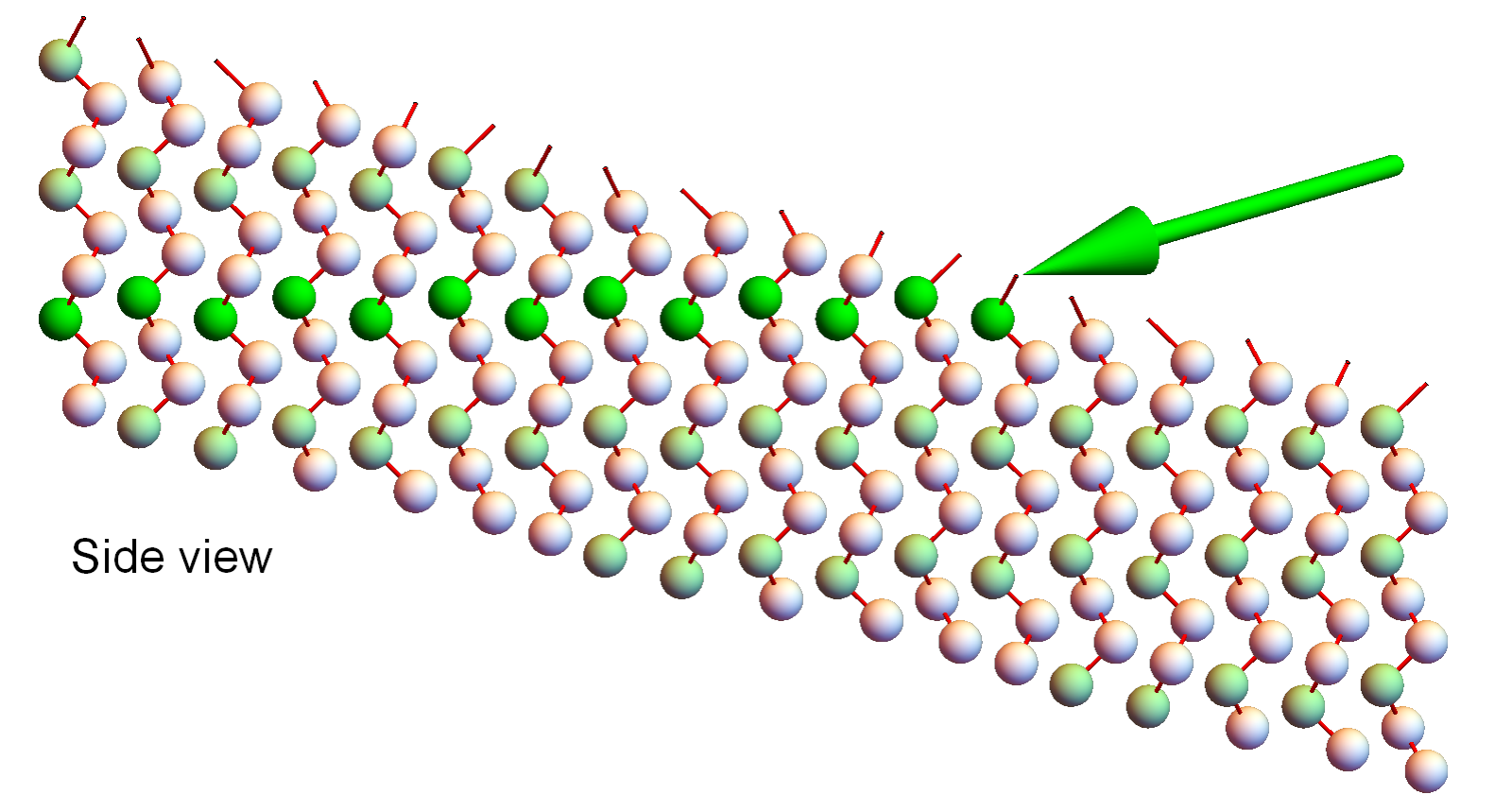}
\includegraphics[width=.95\columnwidth]{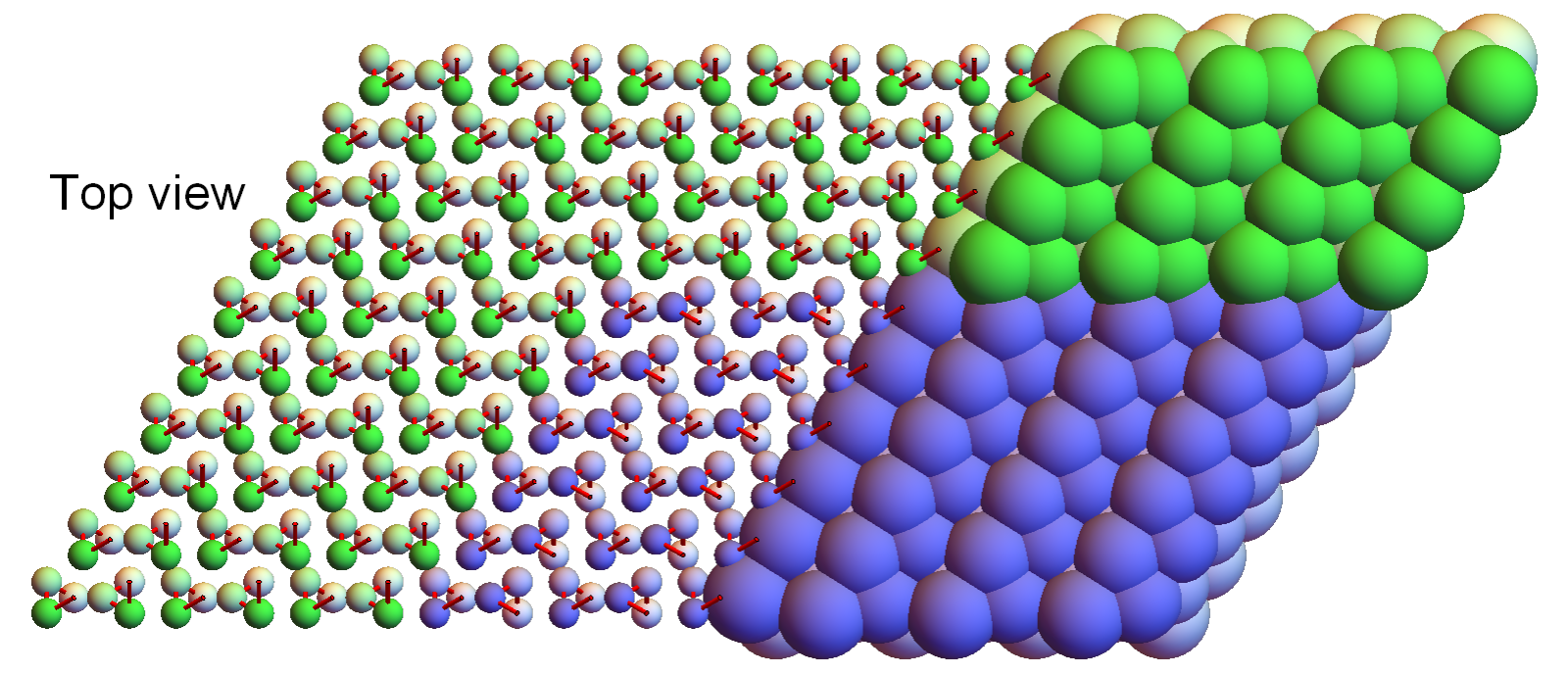}
\includegraphics[width=.95\columnwidth]{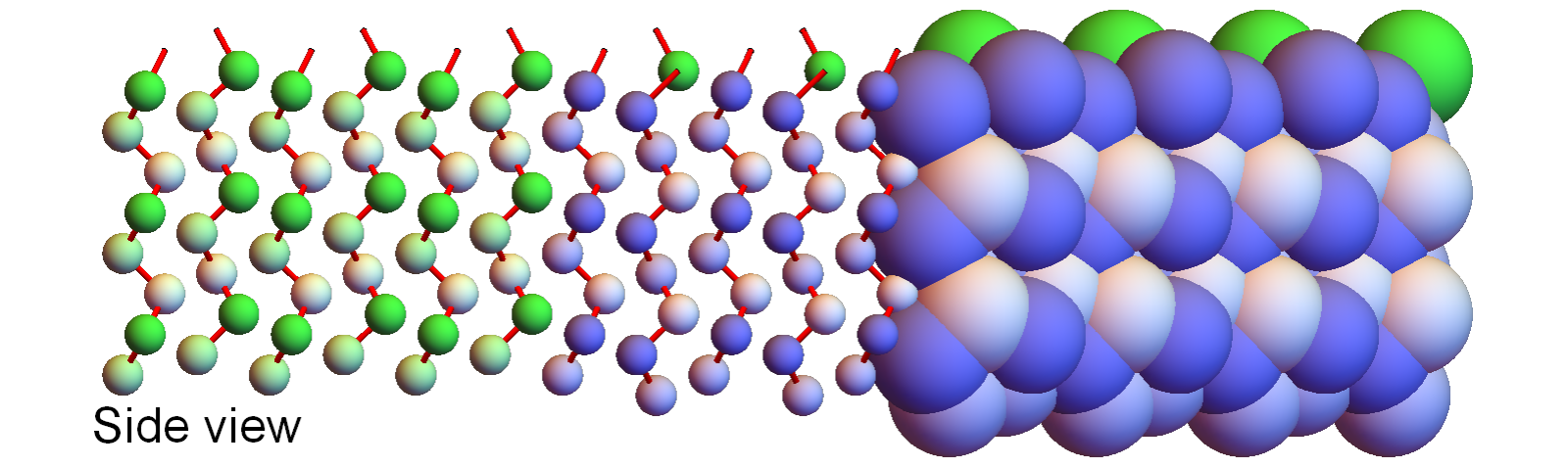}
\caption{\CO Choosing a plane of the highlighted atoms as the top surface results in a buckled surface in the continuously $60^\circ$-rotated-rows model. A 1~\AA\ step down (green to blue) is realized by removing every second top layer atom.}\label{Fig:modr606}%
\end{figure}

\begin{figure}%
\includegraphics[width=.95\columnwidth]{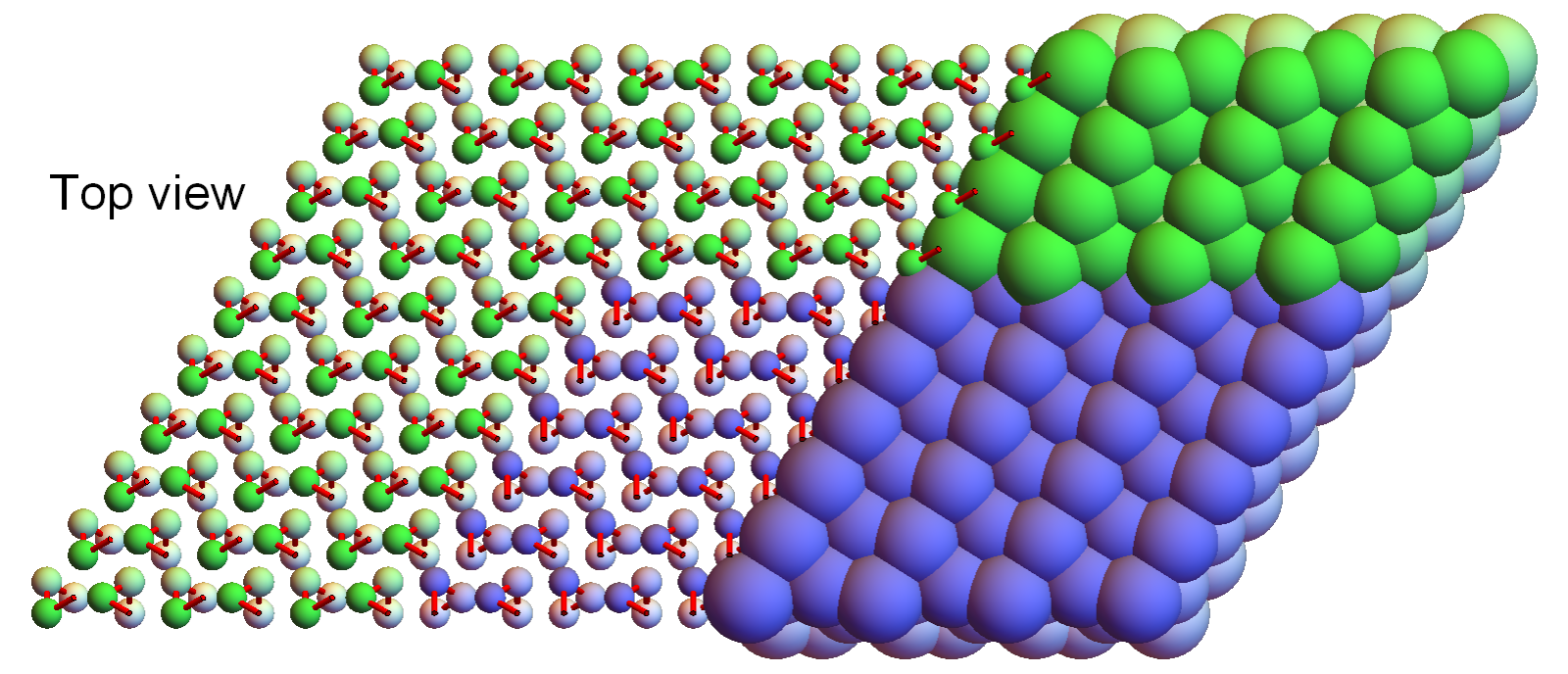}
\includegraphics[width=.95\columnwidth]{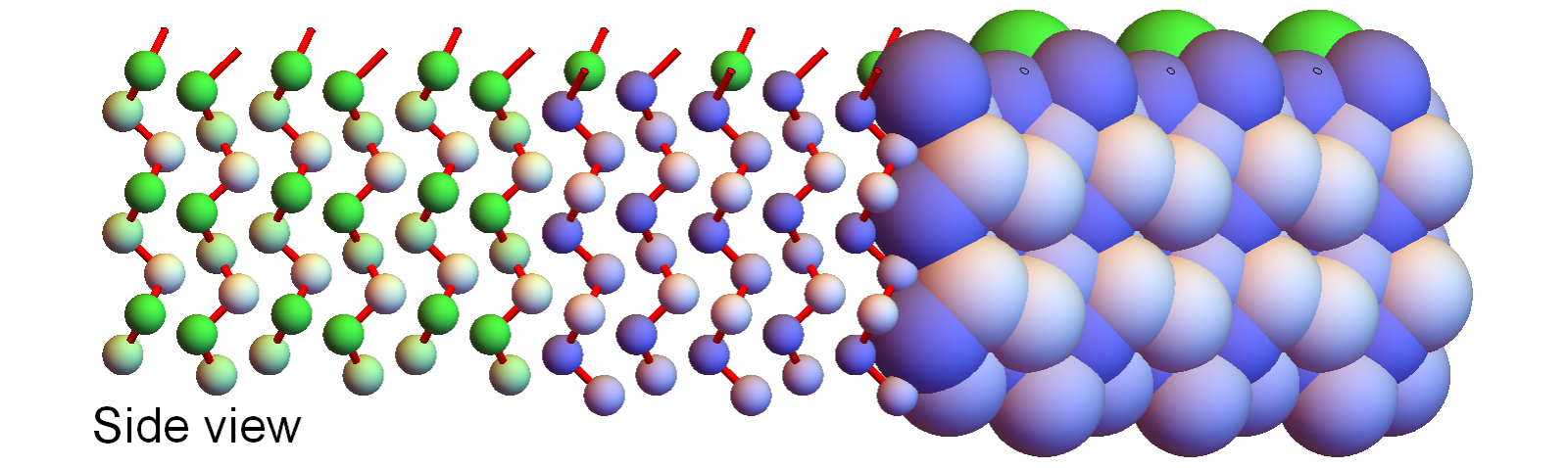}
\caption{\CO Top and side view of a ball and stick model of $60^\circ$ rotated rows, rotating back and forth. A 1~\AA\ step down (green to blue) is realized by removing every second top layer atom.}\label{Fig:modr602}%
\end{figure}

\begin{figure}%
\hfill\includegraphics[width=.4\columnwidth]{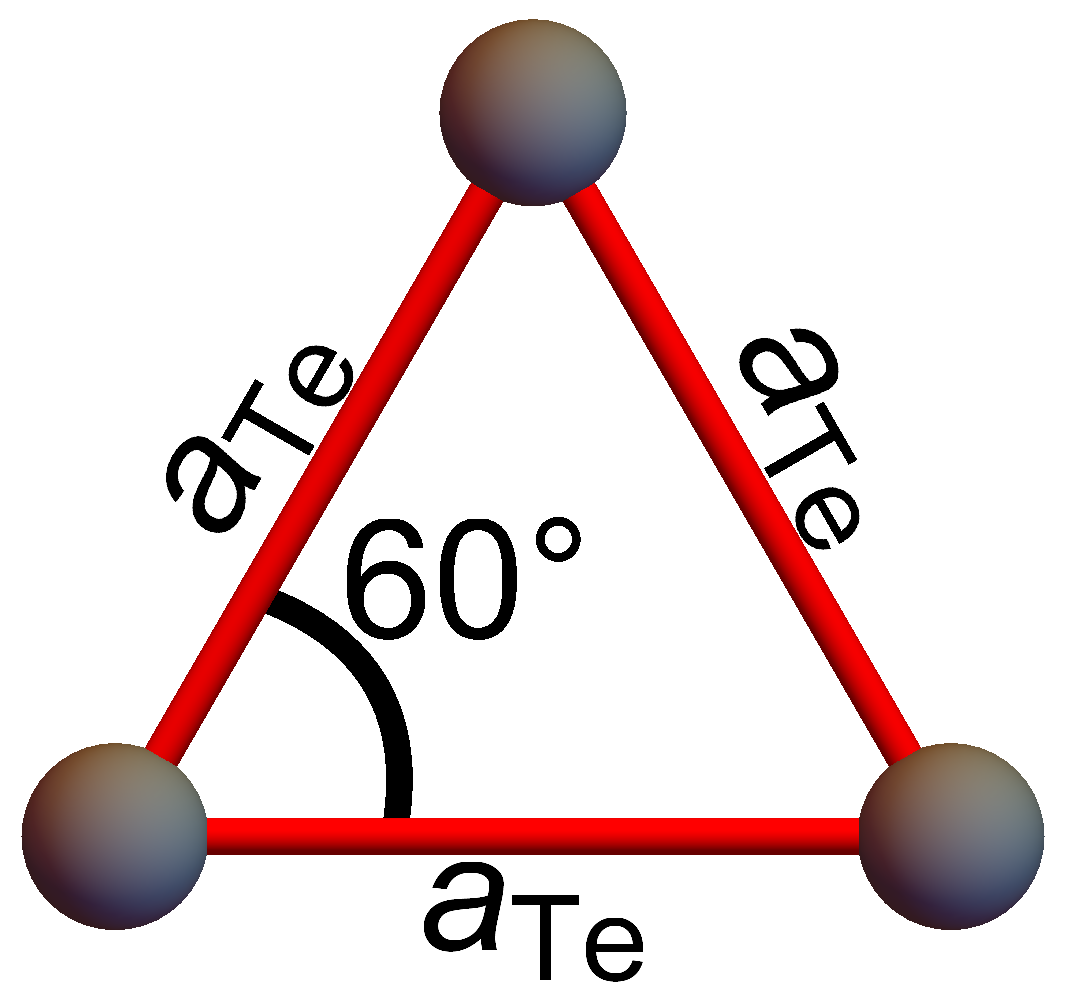}\hfill%
\includegraphics[width=.4\columnwidth]{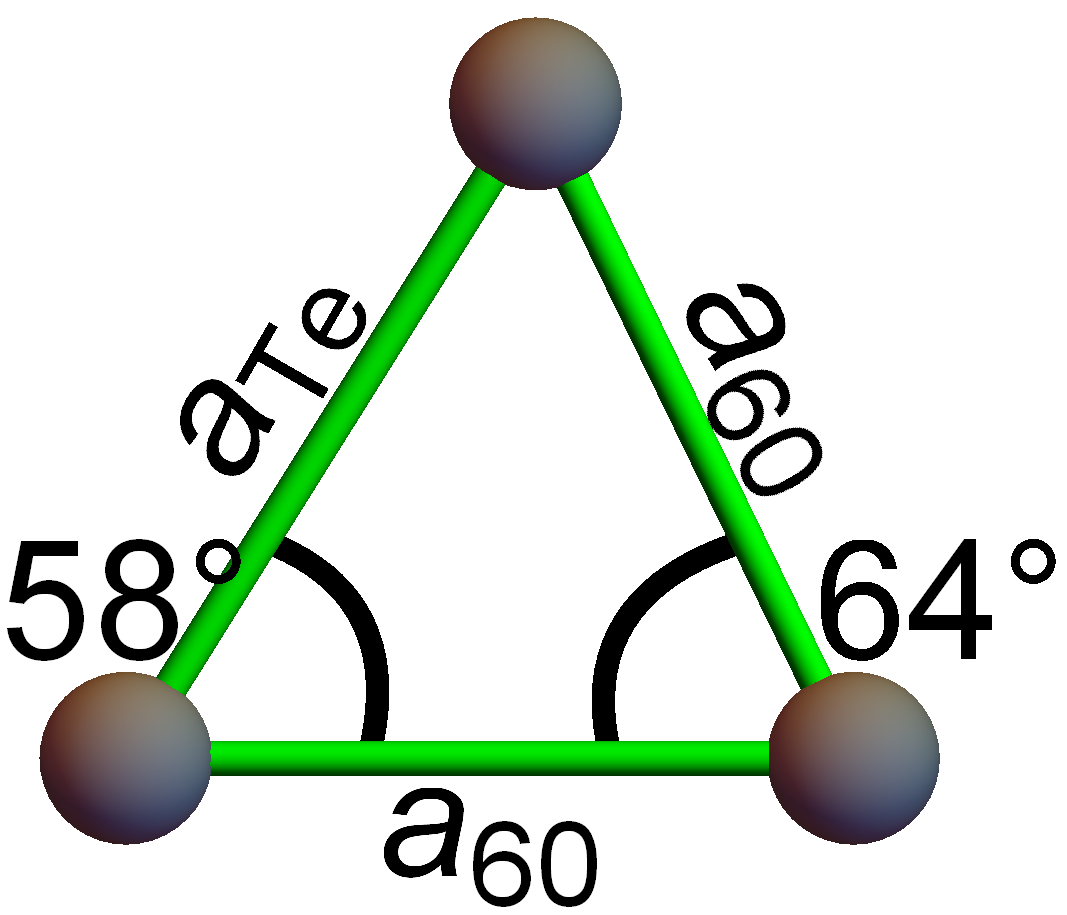}\hfill%
\caption{\CO Regular Te lattice with lattice constant $a_\mathrm{Te}=4.56$~\AA\ {\em vs.} distorted lattice with two shorter lattice directions of $a_{60}=4.20$~\AA.}\label{Fig:moddist}%
\end{figure}

We considered several models to explain the observed structure displayed in Fig.~\ref{Fig:5x2:2} and \ref{Fig:5x2:1}. The models are represented here as sticks and balls. All models are base on a line defect in which adjacent rows are allowed to rotate by $60^\circ$ either clockwise or counterclockwise. The viability of the proposed models are based on these six criteria to be fulfilled: 
\begin{enumerate}
\item The covalent bonds in the Te columns remain unchanged
\item The minimal atomic distances in neighboring columns stays at $R=3.49$~\AA
\item A step height of ${\sim}1$~\AA\ is possible
\item The step has to `work' in a second orientation
\item An integer multiple of the resulting period has to be close to $21.6$~\AA
\item A pattern shift of one row (${\sim}4$~\AA) on a downward step has to be inferrable
\end{enumerate}
Continuing the rotation in one direction (Fig.~\ref{Fig:modr6061}) leads to a natural period of 6 but the surface would be inclined by ${\sim}15.2^\circ$. A single 1~\AA\ step could naively be realized by skipping one rotation (Fig.~\ref{Fig:modr6061}). Unfortunately, this only works across one step direction. In a second step direction atoms in every second row across the step get pushed too close together. Alternatively, terminating the surface at any of the proposed planes highlighted in Fig.~\ref{Fig:modr606} corrects this problem. This termination leads to a buckled surface. The 1~\AA\ step could be realized by removing every second surface atom (Green to blue in Fig.~\ref{Fig:modr606}). Since this does not alter the underlying lattice such a step works in any direction.
The rotation could also simply rock back and forth (Fig.~\ref{Fig:modr602}), or be an arbitrary combination. In fact there appears to be no difference in the final structure shown in Fig.~\ref{Fig:modr606} and Fig.~\ref{Fig:modr602}. Furthermore, this model generates a $2\times 1$ reconstruction which likely becomes more complicated to reduce or eliminate the number of dangling bonds.

A more refined model should include a slight rotation of the Te columns to compensate for the slight lattice distortion that is incurred. The lattice formed by the Te columns changes from an equilateral triangle to an isosceles triangle (Fig.~\ref{Fig:moddist}). 

\newcommand{\thl}[1]{\textbf{#1}}
\definecolor{MG}{gray}{0.4}
\newcommand{\tdm}[1]{\textcolor{MG}{#1}}

\begin{table}%
\begin{tabular}{l||l|l||l|l||l}
&$a_\mathrm{Te}$ (\AA)&Row dist. (\AA)&$a_{60}$ (\AA)&Row dist. (\AA)&FFT (\AA)\\
\hline
\hline
 1 & 4.46 & 3.86 & 4.20 & 3.56 &\\
\hline
 2 & \thl{8.91 (2.1\%)} & \tdm{7.72 (17\%)}& 8.40 (8.3\%)& \tdm{7.12 (26\%)}& 9.1 \\
 5 & \tdm{22.3 (6.7\%)}& 19.3 (7.8\%)& \tdm{21.0 (1.0\%)}& 17.8 (17\%)&20.8\\
 6 & \tdm{26.7 (22\%)}& 23.2 (10\%)& \tdm{25.2 (17\%)}& \thl{21.4 (2.8\%)} &20.8\\
\hline
 3 & \thl{13.4 (2.2\%)}& \tdm{11.6 (13\%)} & 12.6 (4.0\%) & \tdm{10.7 (22.4\%)} & 13.1\\
 4 & \tdm{17.8 (13\%)} & \thl{15.4 (0.65\%)} & \tdm{16.8 (7.7\%)}& 14.2 (8.4\%) & 15.5\\
\end{tabular}
\caption{Calculated distances for multiple of the lattice constant assuming the regular ($a_\mathrm{Te}$) and the $60^\circ$ ($a_\mathrm{60}$) phase. Inter-atomic distances 
as well as row-row distances are considered. The last column shows the FFT measured distances for the presumed $2\times6$ and $3\times4$ reconstructions. The percentage deviations ($p=100\cdot|d_\mathrm{FFT}/d_\mathrm{calc}-1|$) are also shown. The best matches are highlighted considering atomic distances for 2 and 3, and row distances for 4, 5, and 6.}
\label{tab:dist}
\end{table}

\section{Additional data}
\label{app:P3D}

\begin{figure}%
\includegraphics[width=.525\columnwidth]{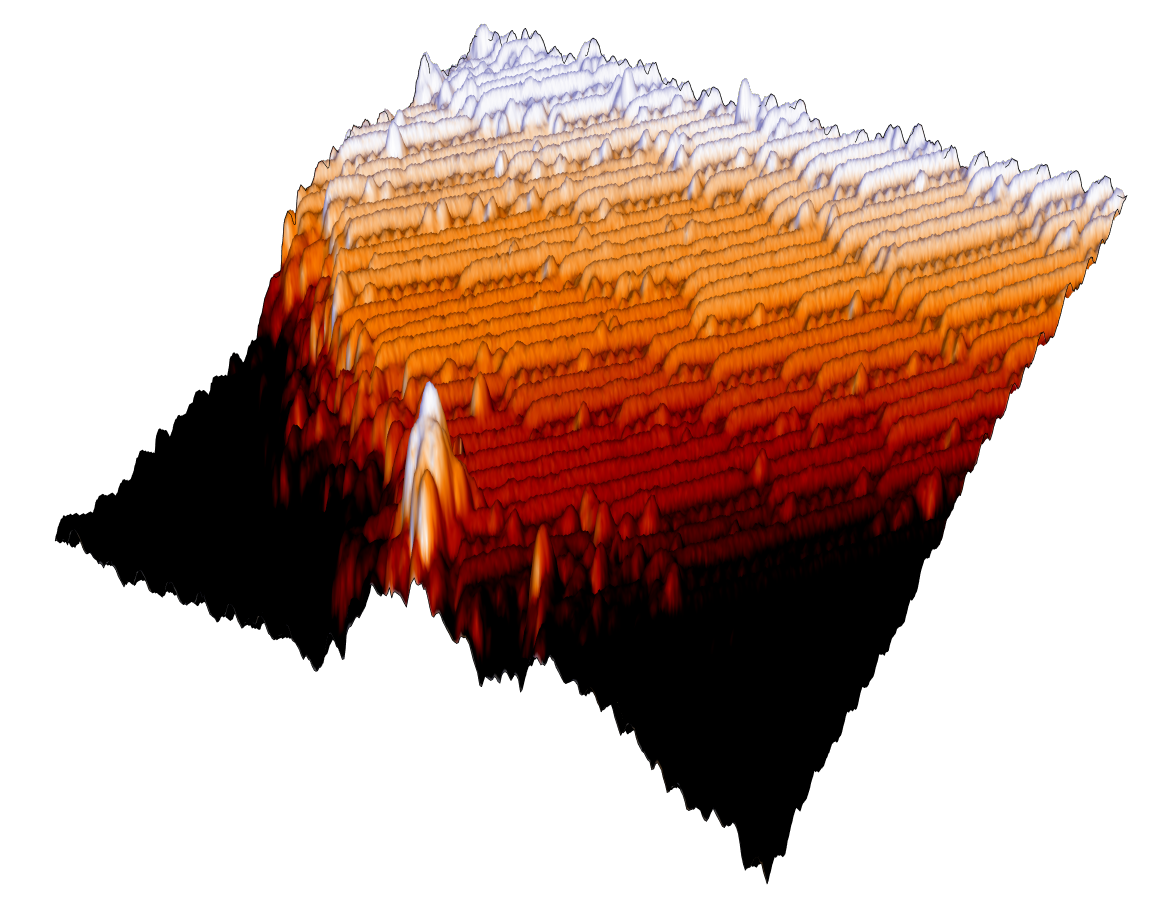}%
\hfill\includegraphics[width=.45\columnwidth]{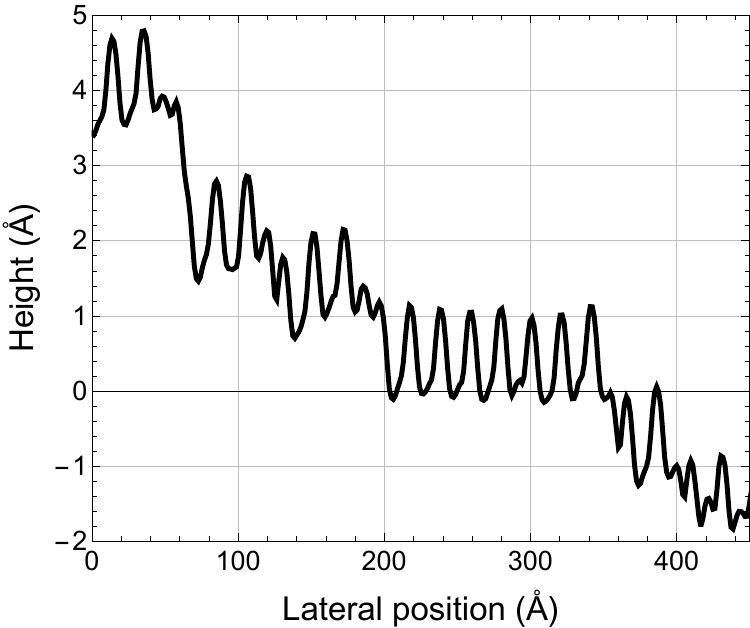}%
\caption{\CO Pseudo 3D rendering of Fig.~\ref{Fig:5x2:2} to visually confirm uniformity of the step heights and longer line section showing one 2~\AA\ and 4 consecutive 1~\AA\ steps.}\label{Fig:sP3D5}%
\end{figure}
Figure \ref{Fig:sP3D5} shows a psuedo 3D rendering of Fig.~\ref{Fig:5x2:2} as well as a longer cross-section. It clearly shows multiple equidistant steps with clean edges. 

\begin{figure}%
\includegraphics[width=.45\columnwidth]{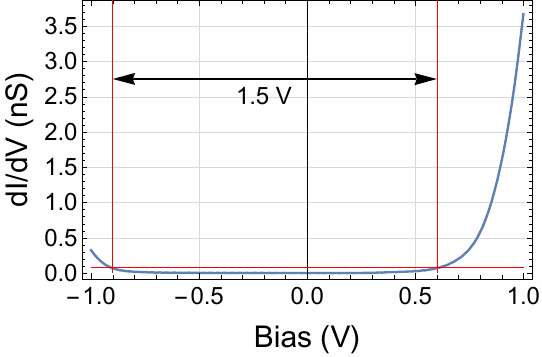}%
\caption{\CO Averaged \didv\ curve of the data shown in Fig.~\ref{Fig:STS1} in the main text showing a band gap of $1.5$~V.}\label{Fig:stsgap}%
\end{figure}
Figure \ref{Fig:stsgap} shows the averaged \didv\ curve of the data shown in Fig.~\ref{Fig:STS1} in the main text. We used this data to give $1.5$~V as a rough estimate for the observed gap.

\section{Scanning tunneling spectroscopy processing}
\label{app:procsts}

As mentioned, the data presented in Fig.~\ref{Fig:STS1} was processed in two ways:

First, the \didv\ spectrum was normalized by dividing by $I(V)/V$ to compensate for high \didv\ signals at larger currents. Here, two steps were taken to avoid large influence of the current noise within the band gap or divisions by zero. The current was bandpass filtered to reduce the worst oscillation mode. Furthermore, currents with an absolute value below $1.5$~pA were replaced with $1.5$~pA to limit noise amplification. This occurs, for the most part, inside of the band gap and does not influence the appearance of the corrected \didv\ curves. And, of course, the value of $\frac{I}{V}|_{V=0}$ was set to 1.

\begin{figure}%
\includegraphics[width=.95\columnwidth]{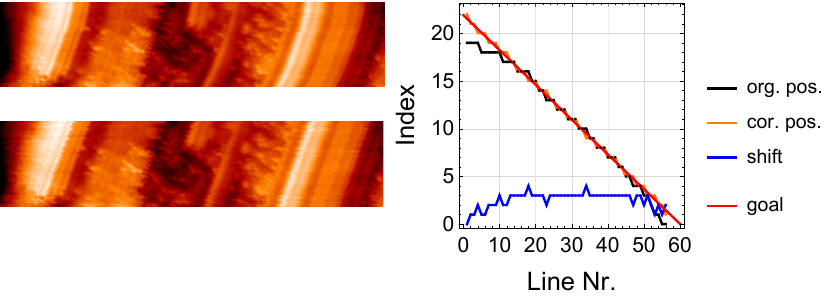}
\caption{\CO Left: original and corrected topography. Right: extracted offsets (black), applied shift (blue), and final position (orange). }\label{Fig:appbow}%
\end{figure}
Second, a slight bow due to piezo creep was eliminated (Fig.~\ref{Fig:appbow}). This was deemed necessary to obtain averaged cross sections along and across the atom rows. Within each scan line the position of the target row was determined by finding the maximum position within a 30 pixel window. This procedure resulted in a good representation of the bow. Subtracting a linear slope from the bow resulted in a pixel offset from 0 to a maximum of 4. The scan lines and spectroscopy data were shifted accordingly and used to generate the cross sections. 
 
\section{FFT of atom row structure on sample~\SB}
\label{app:ffts2app}

\begin{figure}%
\hfill\includegraphics[width=.95\columnwidth]{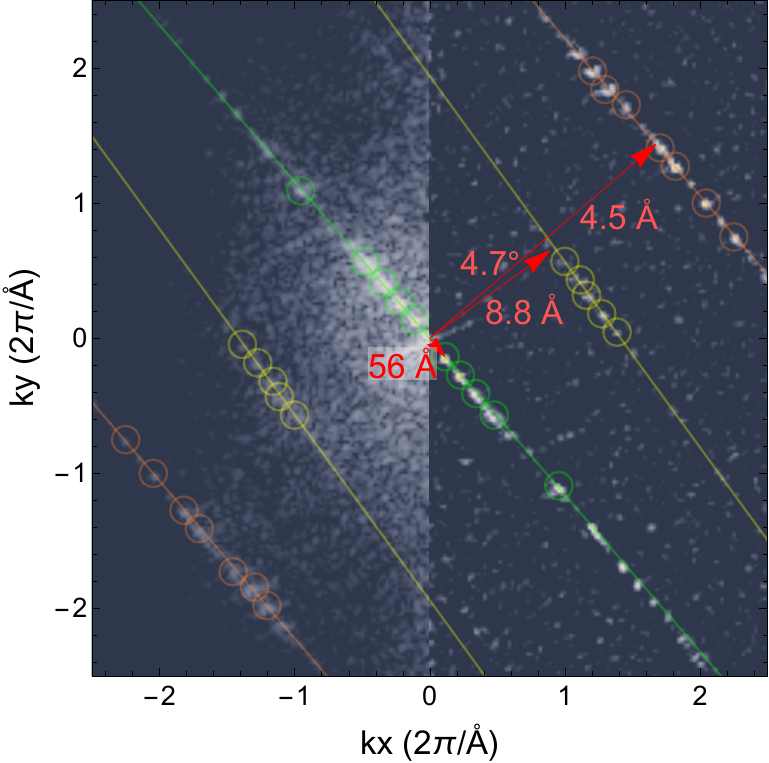}%
\caption{\CO FFT image of Fig.~\ref{Fig:complex2}b) showing diffuse spots forming rows through the center (green) and at two offsets (yellow, orange). While the orange line is parallel to the center line, the yellow line has an angle offset of $4.7^\circ$.}\label{Fig:sifft1}%
\end{figure}

Figure \ref{Fig:sifft1} shows the FFT power spectrum of Fig.~\ref{Fig:complex2}b). The major spots fall along three lines marked in green, yellow and orange. The spots on the center line (green) stem mostly from the atom rows, with the innermost one indicating  a distance of $5.6$~nm. This is consistent with the observed average row--row distance. The outer line runs parallel to the center line at a real-space distance of $4.5$~\AA. This is consistent with the atom spacing along a row. Finally, the yellow line has an angle of $4.7^\circ$ with respect to the center line and a real-space distance of $8.8$~\AA\ to the FFT center. It represents the slanted aligned atoms in between the rows. 

%\begin{figure}%
%\includegraphics[width=.95\columnwidth]{4x3_comb_32.pdf}
%\caption{\CO (a) Example of the $4\times3$ reconstruction found on sample \SA. (b) Image of the terrace only (Yellow box in (a)). (c) FFT of (b). (Imaging parameters: (a) $110\times110$~\nms, $\Vb=3.75$~V, $I=20$~pA, (b) $55\times55$~\nms, $\Vb=3.5$~V, $I=20$~pA)}\label{fig:3x4fig_app2}%
%\end{figure}

\end{document}